\documentclass[a4paper,12pt]{article}

\usepackage{amsmath, amsthm}
\usepackage{tikz}
\usetikzlibrary{arrows,positioning,3d,fit,calc,backgrounds,arrows.meta,shapes.geometric}
\usepackage{graphicx}
\usepackage{xcolor}
\usepackage{subcaption}
\usepackage{newtxtext,newtxmath}
\usepackage[scaled=0.5]{helvet}
\usepackage{inconsolata}
\usepackage{setspace}
\usepackage[utf8]{inputenc}
\usepackage[T1]{fontenc}

\usepackage{geometry}
\usepackage{booktabs} 
\usepackage{float}

\newtheorem{prop}{Proposition}
\newtheorem{lemma}{Lemma}
\newtheorem{cor}{Corollary}

\theoremstyle{definition}
\newtheorem{define}{Definition}

\newtheorem{ex}{Example}

\usepackage[unicode=true, colorlinks=true, citecolor=black, linkcolor=black, urlcolor=black]{hyperref}
\usepackage[round]{natbib} 
\defcitealias{USDOJ2023}{DOJ \& FTC, 2023}

\usepackage[title]{appendix}

\title{\textbf{A Network Approach to Merger Analysis}}
\author{Kota Murayama\thanks{Email: kotamurayama@cuhk.edu.hk.}\\[0.5em]
The Chinese University of Hong Kong}
\date{December 10, 2026}

\begin{document}
\maketitle
\onehalfspacing

\begin{abstract}
This paper develops a unified approach to analyzing how substitution and complementarity jointly shape merger effects under multiproduct Bertrand competition with linear demand.
The key idea is to incorporate product ownership into a network of demand interactions so that a merger amounts to a change in link weights.
The resulting representation of markup changes separates local pricing pressures from their propagation.
For a merger between two single-product firms, a common--relative decomposition shows that internalizing substitution raises the insiders' average markup and narrows their gap; internalizing complementarity has the opposite effects.
The decomposition identifies a threshold for markup asymmetry beyond which the insiders' prices move in opposite directions.
For a merger within one of two complementary markets, price changes in both markets are amplified when stronger substitution and complementarity links are concentrated on the same products in the other market.
Whether stronger propagation mitigates consumer harm depends on the alignment between cross-market demand links and product quantities.
An analyst who does not observe cross-market links may therefore face a range of possible consumer-surplus effects.
Under suitable conditions, I show that greater quantity concentration in the complementary market predicts a wider range.
\vspace{1em}
\vspace{1em}
\end{abstract}

\newpage
\onehalfspacing 
\section{Introduction}
The price effects of a merger depend on which demand interactions are internalized and how the resulting pricing pressures propagate across products.
When Whirlpool acquired Maytag in 2006, both firms sold washing machines and clothes dryers.
The merger created upward pricing pressure by internalizing substitution within each market and downward pricing pressure by internalizing complementarity across markets.
Higher dryer prices may induce rivals to lower their washing machine prices through complementarity, and these price cuts may in turn amplify the initial increase in dryer prices.
Despite similar increases in market concentration, the price effects of the merger differed markedly across the two markets.\footnote{\citet{AshenfelterHoskenWeinberg2013} find no systematic evidence of a price effect for washing machines but estimate a price increase of about 14 percent for Whirlpool dryers introduced after the merger.}

How do substitution and complementarity shape the direction and magnitude of merger effects on prices and welfare?
To address this question, I develop a network approach to merger analysis in a multiproduct Bertrand model with signed linear demand.
The key idea is to integrate demand interactions and product ownership into a single network.
A merger then amounts to a local change in the network, and the resulting pricing shocks propagate through the network to determine equilibrium price changes.
This representation yields a linear system that accounts for feedback from all products but has only the merging firms' prices as unknowns.

The reduced system shows why the prices of products owned by the merging firms (the insiders) can move in different directions.
In a merger of complements, one insider's price can rise even without changes in marginal costs.
Consider a merger between a washing machine producer and a dryer producer.
Internalizing complementarity creates downward pricing pressure on both products because lowering either price stimulates demand for the other.
If dryers have a higher markup than washing machines, however, the merged firm has a stronger incentive to lower its washing machine price than its dryer price.
Cutting the washing machine price can stimulate demand for dryers enough to induce the merged firm to raise its dryer price.

More generally, when two single-product firms merge, changes in the insiders' normalized markups decompose into \emph{common} and \emph{relative} components.
If the products are substitutes, the common component raises the average and the relative component narrows the gap.
If they are complements, the common component lowers the average and the relative component widens the gap.
When the initial gap is sufficiently large relative to the average, the relative component dominates the common component in magnitude, and the higher-markup insider's price falls after a merger of substitutes or rises after a merger of complements.
This decomposition holds for general demand interactions and ownership structures of outside products.

At the market level, a merger within one of two complementary markets raises prices in that market (the focal market) and lowers prices in the other.
The strength of propagation depends on whether products more strongly affected by price changes in the focal market also transmit these effects more strongly within their own market.
The network representation isolates the role of this alignment by comparing different arrangements of the same link strengths.
Specifically, the stronger substitution and complementarity links of two products in the complementary market are reassigned to one product and the weaker links to the other.
For given initial pricing pressures, this reallocation, called \emph{joint sorting}, amplifies both the average price increase in the focal market and the average price decrease in the complementary market.

The merger's effect on consumer surplus depends on the balance between losses in the focal market and gains in the complementary market.
The net effect of joint sorting is ambiguous because it amplifies price changes in both markets.
For a given set of price reductions, the gains in consumer surplus are greater when larger reductions occur for products with larger quantities.
Under joint sorting, the price of the product receiving stronger links falls by more than that of the other product.
Suppose this product has the smaller of two given quantities in the original network but the larger in the sorted network.
Holding the two products' combined quantity fixed, widening the quantity gap makes the merger's effect on consumer surplus more favorable in the sorted network relative to the original one.

These insights are useful for merger assessment even when the underlying demand network is only partially observed.
Market-by-market demand estimation may reveal within-market substitution but leave cross-market complementarity unknown.
In this case, the range of possible consumer-surplus effects can be computed over all admissible demand interactions consistent with observed pre-merger quantities and within-market substitution.
The width of this range, which captures the uncertainty arising from missing demand information, is related to quantity concentration in the complementary market.

For illustration, suppose the complementary market consists of only two single-product firms.
Two assignments with the firms' cross-market links interchanged yield the same pair of price reductions but differ in which product experiences the larger reduction.
The greater the quantity gap between the two firms, the larger the difference between the resulting consumer-surplus effects.
This simple comparison extends to more general complementary markets that satisfy \emph{portfolio symmetry}: firms compete across common product lines, and substitution patterns are symmetric across firms.\footnote{Formally, each firm offers one product of each type, and within-market demand interactions are invariant to permutations of firms' portfolios that preserve product types. For example, if car rental firms each offer economy cars and SUVs, substitution between vehicles depends on their categories and whether they are offered by the same firm, but not on firm identity.}
Under this symmetry, greater quantity concentration in the sense of multivariate majorization expands the range of possible consumer-surplus effects.\footnote{Under multivariate majorization, a quantity distribution is less concentrated if it can be obtained from another by averaging firms' quantity profiles using a doubly stochastic matrix. For fixed total rentals of each vehicle type, two equally sized rental firms specializing in different vehicle types have a more concentrated distribution than firms with identical rental profiles. See Proposition~\ref{prop:majorization-welfare-intervals} for precise conditions.}
Even at fixed overall market shares, greater specialization in different product lines can increase uncertainty in merger assessment.

Finally, I apply these results to three issues in merger assessment: prediction bias from neglecting complementarity, a limitation of concentration-based screening, and the informativeness of additional demand observations.
First, an analyst evaluating a portfolio merger may focus on the internalization of substitution between products in the focal market.
Ignoring newly internalized cross-market complementarity can then lead the analyst to overpredict or underpredict the average price increase in that market.
Second, a merger with a smaller increase in the Herfindahl--Hirschman index (HHI) can cause a greater loss in consumer surplus because it generates smaller gains in the complementary market.
Third, the relative informativeness of cross-market demand observations depends on the size of the complementary market.
When this market is small, observing a smaller firm's cross-market links may yield tighter bounds on the consumer-surplus effect than observing a larger firm's, even when both observations reveal the same strength of complementarity.

\paragraph{Related Literature.}
This paper contributes to the theoretical literature on horizontal mergers, particularly in environments with interdependent markets or heterogeneous product-level demand interactions.\footnote{For surveys of horizontal merger analysis, see \citet{Whinston2007} and \citet{AskerNocke2021}.}
Existing studies of interdependent markets examine two distinct competitive environments.
The first consists of complementary markets, where products are substitutes within markets but complements across markets, as with flights and hotel rooms \citep{EconomidesSalop1992,Choi2008,Weisman2005}.
The second features competition between systems of complementary products or between complete systems and their components, as with preassembled computers and separately sold components \citep{Beggs1994,Nalebuff2000,Quint2014,ZhangZhang2006}.

The literature on network oligopoly examines heterogeneous demand interactions among products.
\citet{UshchevZenou2018} study Bertrand competition among differentiated products connected by a network of substitution links.
\citet{ElliottGaleotti2019} analyze mergers across interconnected local markets under both price and quantity competition.
Recent work combines network models of oligopoly with data to quantify market power and the effects of ownership.
\citet{Pellegrino2024} develops a general equilibrium model in which product characteristics determine the network of rivalry among firms and uses it to quantify market power among US public firms.
\citet{EdererPellegrino2025} incorporate common ownership into this framework to quantify its welfare effects.
Most closely related, \citet{CarvalhoDengLecceseLoseto2026} develop merger screening measures based on a network of diversion ratios and evaluate their performance using data from the European automobile market.

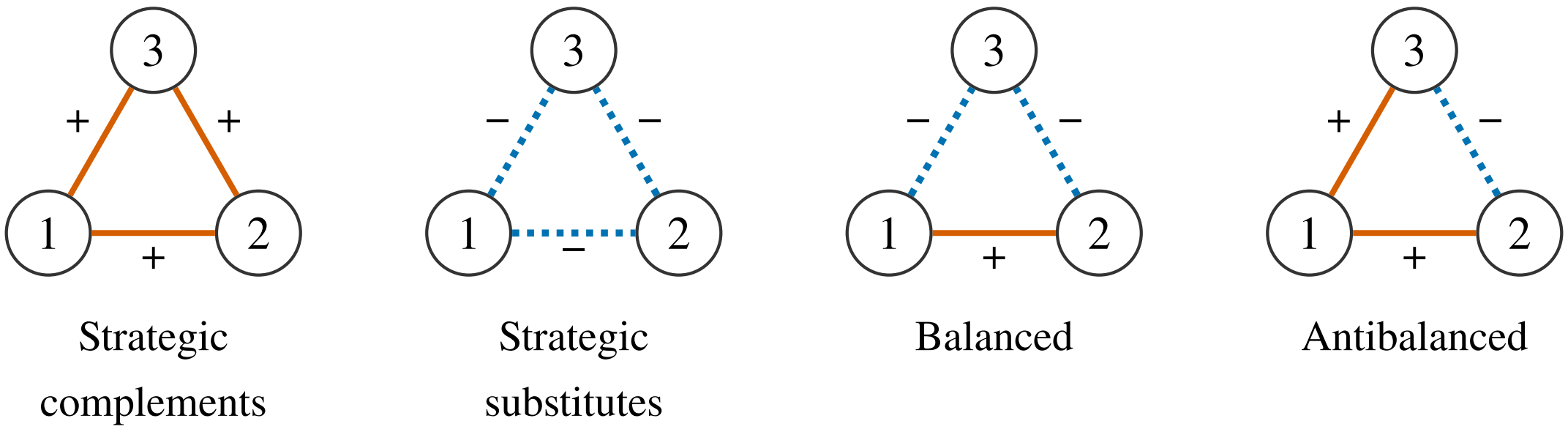
\begin{figure}[H]
\centering
\begin{tikzpicture}
\definecolor{cbOrange}{RGB}{213,94,0}
\definecolor{cbBlue}{RGB}{0,114,178}
\tikzset{
    prodnode/.style={circle,draw=black!80,thick,fill=white,
        minimum size=1.8em,inner sep=0pt,font=\bfseries},
    positive/.style={cbOrange,solid,line width=1.5pt},
    negative/.style={cbBlue,dotted,line width=1.8pt},
    edgelabel/.style={font=\small,text=black,inner sep=1pt},
    typelabel/.style={font=\small,align=center,anchor=north,
        text width=3.2cm}
}
\foreach \panel/\offset/\leftid/\rightid/\topid/\baseedge/\leftedge/\rightedge/\basesign/\leftsign/\rightsign in {
    A/0/1/2/3/positive/positive/positive/+/+/+,
    B/3.8/1/2/3/negative/negative/negative/-/-/-,
    C/7.6/1/2/3/positive/negative/negative/+/-/-,
    D/11.4/1/2/3/positive/positive/negative/+/+/-
}{
    \begin{scope}[xshift=\offset cm]
        \node[prodnode] (\panel-L) at (-0.95,0) {$\leftid$};
        \node[prodnode] (\panel-R) at (0.95,0) {$\rightid$};
        \node[prodnode] (\panel-T) at (0,1.65) {$\topid$};
        \draw[\baseedge] (\panel-L) --
            node[edgelabel,below=2pt] {$\basesign$} (\panel-R);
        \draw[\leftedge] (\panel-L) --
            node[edgelabel,above left=1pt] {$\leftsign$} (\panel-T);
        \draw[\rightedge] (\panel-R) --
            node[edgelabel,above right=1pt] {$\rightsign$} (\panel-T);
    \end{scope}
}
\node[typelabel] at (0,-0.65) {Strategic\\complements};
\node[typelabel] at (3.8,-0.65) {Strategic\\substitutes};
\node[typelabel] at (7.6,-0.65) {Balanced};
\node[typelabel] at (11.4,-0.65) {Antibalanced};
\end{tikzpicture}
\caption{Four sign patterns of strategic interactions among three products.
Solid orange links represent strategic complementarity, and dotted blue links represent strategic substitutability.}
\label{fig:strategic_interaction_signs}
\end{figure}

My framework accommodates rich demand structures featuring both interdependent markets and heterogeneous product-level demand interactions.
Figure~\ref{fig:strategic_interaction_signs} illustrates four representative sign patterns of strategic interactions among three products.
The first two networks correspond to standard differentiated-product Bertrand and Cournot competition among substitutes, respectively.
Under Bertrand competition, the balanced network represents complementary markets, with products 1 and 2 in one market and product 3 in the other.
The antibalanced network represents system-component competition, with the system product 1 competing with its components, products 2 and 3.\footnote{The terms ``balanced'' and ``antibalanced'' come from the theory of signed graphs \citep{Harary1953,Harary1957}.}
Under Cournot competition, where substitution and complementarity are defined in terms of inverse demand, these correspondences are reversed.

Allowing for such demand structures has two analytical benefits.
First, the framework identifies properties of merger effects that are robust across competitive environments and relates differences in outcomes to the sign structure of the demand network.
For example, under Bertrand competition, even without marginal cost reductions, a merger between two single-product firms selling substitutes can lower an insider's price in system-component competition but not in complementary markets.
Second, by allowing the strength of complementarity to vary across product pairs, the framework enables new comparative statics, such as how reallocating cross-market demand links affects the propagation of merger-induced pricing pressures.

Other recent approaches to tractable oligopoly and merger analysis exploit the structure of aggregative or potential games.
\citet{NockeSchutz2018b} establish type aggregation under CES and multinomial logit demand.
\citet{NockeSchutz2025a} and \citet{NockeWhinston2022} exploit this property to analyze mergers.
On potential games, \citet{NockeSchutz2026} characterize demand systems with substitution and complementarity that admit transformed potentials.
\citet{NockeSato2026} reduce a mixed-bundling game to a potential game in which each firm chooses a common markup and apply this approach to merger analysis.
Relative to these papers, my work focuses on how merger effects depend on structural features of the demand network, such as balance and the concentration of link strengths.

My analytical method draws on the literature on network games.
In a linear-quadratic network game, \citet{Ballester2006} relate Nash equilibrium actions to Katz--Bonacich centrality and study how removing a player affects aggregate equilibrium activity.
Subsequent work examines link removals \citep{Ballester2010} and link reallocations \citep{BelhajBervoetsDeroian2016}.
\citet{SunZhaoZhou2023} provide a unified analysis of these changes in network structure.
I extend these ideas to signed networks and show how the sign structure of the network and the allocation of link strengths jointly determine the equilibrium effects of network changes.\footnote{In fact, joint sorting  generalizes the neighborhood switch of \citet{BelhajBervoetsDeroian2016} to weighted, balanced signed networks. Whereas they study its effects on aggregate utility, I study its effects on network propagation.}

Finally, my analysis of partially observed demand networks relates to \citet{GaleottiGolubGoyalTalamasTamuz2026}, who study welfare-improving interventions in a Bertrand model with substitutes and complements.
They establish conditions under which a planner can use noisy demand information to design per-unit taxes and subsidies that increase total surplus with high probability.
I instead characterize the range of possible consumer-surplus effects of a given merger when within-market demand links are observed but cross-market links are not.

\paragraph{Outline of the Paper.}
Section~2 introduces the model, and Section~3 derives a simplified representation of equilibrium markup effects.
Section~4 presents the main results, and Section~5 applies them to merger assessment.
Section~6 considers extensions, and Section~7 concludes.
All proofs are collected in the appendix.

\section{Model}
Consider a multiproduct Bertrand model with linear demand. There are $n$ products and $m$ firms, where $n\geq m\geq 1$. Let $N\equiv\{1,\dots,n\}$ and $M\equiv\{1,\dots,m\}$ denote the sets of products and firms, respectively. An \textit{ownership structure} $\mathcal O\equiv(O_f)_{f\in M}$ assigns to each firm $f\in M$ a product portfolio $O_f\subseteq N$, with the nonempty portfolios forming a partition of $N$. Each firm $f$ with $O_f\neq\emptyset$ chooses the price vector $(p_i)_{i\in O_f}\in\mathbb R_{++}^{|O_f|}$ for the products in its portfolio. A firm with $O_f=\emptyset$ chooses no prices. Let $\mathbf p\equiv(p_1,\dots,p_n)^\top\in\mathbb R_{++}^n$ denote the vector of all product prices. 

\paragraph{Demand function.}
Following the representative-consumer foundation for linear demand \citep{LaFrance1985,AmirEricksonJin2017,NockeSchutz2017}, consider a consumer with quasilinear utility over $n$ differentiated products and an outside good. Let $\mathbf q\equiv(q_1,\dots,q_n)^\top\in\mathbb R_+^n$ denote consumption of the differentiated products, and let $q_0\in\mathbb R_+$ denote consumption of the outside good. Normalize the price of the outside good to one.

Preferences are parameterized by $\boldsymbol\theta\equiv(\theta_1,\dots,\theta_n)^\top\in\mathbb R_{++}^n$ and a symmetric zero-diagonal matrix $\mathbf G\equiv[g_{ij}]$. Let $\mathbf I$ denote the $n\times n$ identity matrix, and assume that $\mathbf I-2\mathbf G$ is positive definite. The consumer's utility is
\begin{equation}
U(\mathbf q,q_0)
=
q_0
+
2\boldsymbol\theta^\top(\mathbf I-2\mathbf G)^{-1}\mathbf q
-
\mathbf q^\top(\mathbf I-2\mathbf G)^{-1}\mathbf q.
\label{eq:utility}
\end{equation}
The positive-definiteness assumption makes the quadratic subutility over the differentiated products strictly concave. Given income $y>0$, the consumer chooses $(\mathbf q,q_0)$ to maximize \eqref{eq:utility} subject to $\mathbf p^\top\mathbf q+q_0\leq y$. When income is sufficiently large, the first-order conditions yield the demand function for each product $i$:
\begin{equation}\label{eq:demand}
q_i
=
\theta_i
-
\frac{1}{2}p_i
+
\sum_{j\neq i}g_{ij}p_j.
\end{equation}

I restrict firms' price choices to profiles that yield strictly positive quantities for all products under \eqref{eq:demand}.\footnote{Because this restriction makes each firm's feasible price set depend on other firms' prices, the equilibrium concept is formally that of generalized Nash equilibrium. For brevity, I refer to it as Nash equilibrium.}
The parameter $\theta_i$ is product $i$'s demand intercept, and $g_{ij}$ is the cross-price effect of product $j$'s price on demand for product $i$.
Under quasilinearity, $\mathbf G$ collects the off-diagonal entries of the Slutsky matrix: distinct products $i$ and $j$ are substitutes if $g_{ij}>0$, complements if $g_{ij}<0$, and independent if $g_{ij}=0$.
I refer to $\mathbf G$ as the \textit{demand network} on the product set $N$.
I write $i$--$j$ for the undirected link between products $i$ and $j$, with weight $g_{ij}=g_{ji}$.
Two canonical classes of demand networks are illustrated below.

\begin{ex}[Balanced network]
A demand network is \textit{balanced} if the set of products $N$ is the union of two disjoint subsets $A$ and $B$, either of which may be empty, such that products are substitutes within each subset and complements across subsets. The nonempty subsets define one or two product markets. Formally, for all distinct $i,j\in N$,
\begin{equation*}
\operatorname{sgn}(g_{ij})
=
\begin{cases}
+1, & \text{if } i,j\in A \text{ or } i,j\in B,\\
-1, & \text{otherwise.}
\end{cases}
\end{equation*}
Ordering the products so that all products in $A$ precede those in $B$ gives the block representation
\[
\mathbf{G}
=
\begin{pmatrix}
\mathbf{G}_{A} & -\mathbf{G}_{AB}\\
-\mathbf{G}_{BA} & \mathbf{G}_{B}
\end{pmatrix},
\]
where $\mathbf{G}_{A}$ and $\mathbf{G}_{B}$ are symmetric zero-diagonal matrices with positive off-diagonal entries, and $\mathbf{G}_{AB}=\mathbf{G}_{BA}^{\top}$ is entrywise positive. Figure~\ref{fig:balanced_market} illustrates a three-product balanced network.

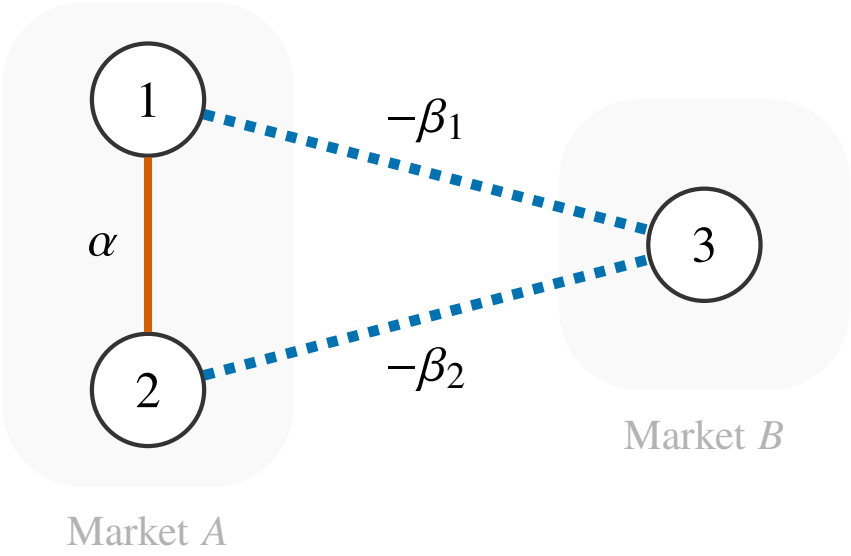
\begin{figure}[H]
\centering
\begin{tikzpicture}[scale=0.8, transform shape, baseline=(current bounding box.center)]
\definecolor{cbOrange}{RGB}{213, 94, 0}
\definecolor{cbBlue}{RGB}{0, 114, 178}
\tikzset{
prodnode/.style={circle, draw=black!80, thick, fill=white, minimum size=2.2em, inner sep=0pt, font=\bfseries},
marketlabel/.style={font=\footnotesize, color=gray!60, anchor=north}
}
\node[anchor=east, transform shape=false] at (-4.8, 0) {
$
\mathbf{G}
=
\begin{pmatrix}
0 & \alpha & -\beta_{1}\\
\alpha & 0 & -\beta_{2}\\
-\beta_{1} & -\beta_{2} & 0
\end{pmatrix}
$
};
\fill[gray!5, rounded corners=15pt] (-3.5, -2.0) rectangle (-1.1, 2.0);
\node[marketlabel] at (-2.3, -2.1) {Market $A$};
\fill[gray!5, rounded corners=15pt] (1.1, -1.2) rectangle (3.5, 1.2);
\node[marketlabel] at (2.3, -1.3) {Market $B$};
\node[prodnode] (1) at (-2.3, 1.2) {$1$};
\node[prodnode] (2) at (-2.3, -1.2) {$2$};
\node[prodnode] (3) at (2.3, 0) {$3$};
\draw[-, cbOrange, line width=1.5pt] (1) -- node[midway, left=2pt] {\color{black}$\alpha$} (2);
\draw[-, cbBlue, dotted, line width=2.0pt] (1) -- node[midway, above=2pt] {\color{black}$-\beta_{1}$} (3);
\draw[-, cbBlue, dotted, line width=2.0pt] (2) -- node[midway, below=2pt] {\color{black}$-\beta_{2}$} (3);
\end{tikzpicture}
\caption{A balanced network with $A=\{1,2\}$ and $B=\{3\}$, where $\alpha,\beta_{1},\beta_{2}>0$. The solid orange link $1$--$2$ represents substitutability, and the dotted blue links $1$--$3$ and $2$--$3$ represent complementarity.}
\label{fig:balanced_market}
\end{figure}

\citet{Harary1953} introduced balance in signed graphs and showed that a signed graph is balanced if and only if every cycle contains an even number of negative links. For example, suppose tea and coffee are substitutes, while sugar is a complement to both. The resulting triangle contains two negative links and is balanced, with markets $\{\text{tea},\text{coffee}\}$ and $\{\text{sugar}\}$.
\hfill $\lozenge$
\end{ex}

\begin{ex}[System-component network]
A demand network is a \textit{system-component network} if $N$ can be partitioned into a nonempty set $C_0$ of complete offerings and $K\geq2$ nonempty component sets $C_1,\dots,C_K$ with the following sign pattern.
Two distinct products $i,j$ are substitutes ($g_{ij}>0$) if at least one belongs to $C_0$ or both belong to the same component set.
They are complements ($g_{ij}<0$) if they belong to different component sets.
Figure~\ref{fig:system_component_network} illustrates the three-product case with $C_0=\{1\}$, $C_1=\{2\}$, and $C_2=\{3\}$.
In this special case, the network is \textit{antibalanced} \citep{Harary1957}.\footnote{A demand network $\mathbf{G}$ is antibalanced if $-\mathbf{G}$ is balanced. A system-component network is antibalanced if and only if each partition element is a singleton.}

\begin{figure}[H]
\centering
\begin{tikzpicture}[scale=0.8, transform shape, baseline=(current bounding box.center)]
\definecolor{cbOrange}{RGB}{213, 94, 0}
\definecolor{cbBlue}{RGB}{0, 114, 178}
\tikzset{
prodnode/.style={circle, draw=black!80, thick, fill=white, minimum size=2.2em, inner sep=0pt, font=\bfseries},
systemlabel/.style={font=\footnotesize, color=gray!60, anchor=north}
}
\node[anchor=east, transform shape=false] at (-4.8, 0) {
$
\mathbf{G}
=
\begin{pmatrix}
0 & \alpha_{1} & \alpha_{2}\\
\alpha_{1} & 0 & -\beta\\
\alpha_{2} & -\beta & 0
\end{pmatrix}
$
};
\fill[gray!5, rounded corners=15pt] (-3.5, -1.2) rectangle (-1.1, 1.2);
\node[systemlabel] at (-2.3, -1.3) {Complete offering};
\fill[gray!5, rounded corners=15pt] (1.1, -2.0) rectangle (3.5, 2.0);
\node[systemlabel] at (2.3, -2.1) {Separate components};
\node[prodnode] (1) at (-2.3, 0) {$1$};
\node[prodnode] (2) at (2.3, 1.2) {$2$};
\node[prodnode] (3) at (2.3, -1.2) {$3$};
\draw[-, cbOrange, line width=1.5pt] (1) -- node[midway, above=2pt] {\color{black}$\alpha_{1}$} (2);
\draw[-, cbOrange, line width=1.5pt] (1) -- node[midway, below=2pt] {\color{black}$\alpha_{2}$} (3);
\draw[-, cbBlue, dotted, line width=2.0pt] (2) -- node[midway, right=2pt] {\color{black}$-\beta$} (3);
\end{tikzpicture}
\caption{A system-component network with the complete offering $1$ and its components $2$ and $3$, where $\alpha_{1},\alpha_{2},\beta>0$. The solid orange links $1$--$2$ and $1$--$3$ represent substitutability, and the dotted blue link $2$--$3$ represents complementarity.}
\label{fig:system_component_network}
\end{figure}
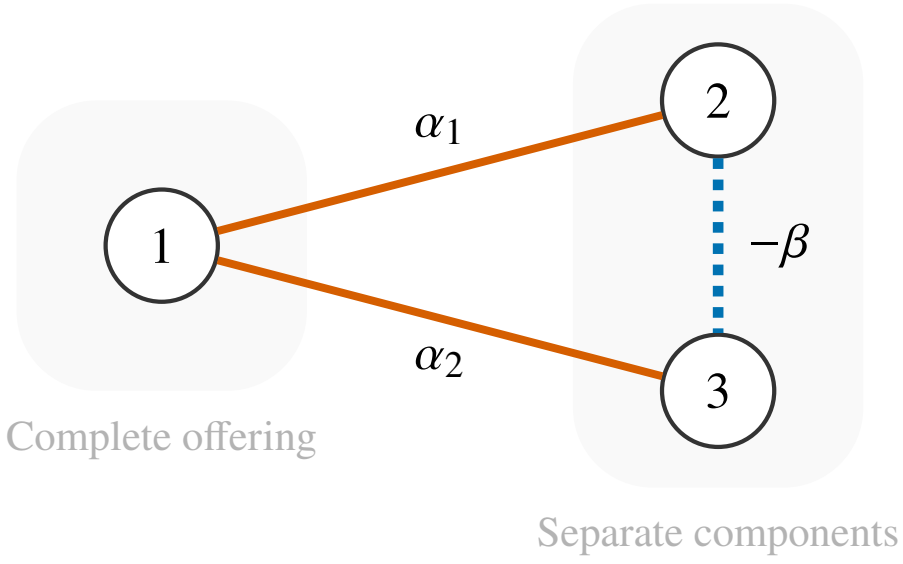
A complete offering may either bundle separately offered components or provide an integrated substitute for them.
For example, it could be a flight-and-hotel package competing with separately booked flights and hotel stays, or a software-as-a-service solution competing with on-premises software and server infrastructure.
\hfill $\lozenge$
\end{ex}

\paragraph{Profit function.}
Let $\mathbf c\equiv(c_1,\dots,c_n)^\top$, where $c_i>0$ is the constant marginal cost of product $i$. Under the demand system in \eqref{eq:demand}, product $i$'s profit contribution is
\begin{equation}
\Pi_i(\mathbf p)
\equiv
(p_i-c_i)q_i
=
(p_i-c_i)\left(
\theta_i-\frac{p_i}{2}+\sum_{j\neq i}g_{ij}p_j
\right).
\end{equation}
Under the ownership structure $\mathcal O$, each firm $f$ chooses $(p_i)_{i\in O_f}$ to maximize its joint profit
\[
\Pi_f(\mathbf p,\mathcal O)
\equiv
\sum_{i\in O_f}\Pi_i(\mathbf p),
\]
taking $(p_j)_{j\notin O_f}$ as given.
If $O_f=\emptyset$, $\Pi_f(\mathbf p,\mathcal O)=0$ by the empty-sum convention.

\paragraph{Merger.}
A merger is modeled as a change in ownership structure and potential changes in marginal costs.
Formally, a merger is a transition from the pre-merger pair $(\mathcal O^{\mathrm{pre}},\mathbf c^{\mathrm{pre}})$ to the post-merger pair $(\mathcal O^{\mathrm{post}},\mathbf c^{\mathrm{post}})$.
The ownership change determines which demand interactions are internalized under common ownership, while changes in marginal costs capture any associated efficiency gains or losses.
I hold the firm index set $M$ fixed throughout the analysis: an acquired firm retains its index but has an empty post-merger portfolio.

This formulation accommodates portfolio mergers, product acquisitions, and partial divestitures. The benchmark ownership change is called an \emph{elementary merger}, in which the two merging firms have singleton pre-merger portfolios. After relabeling firms and products if necessary, let $O_1^{\mathrm{pre}}=\{1\}$ and $O_2^{\mathrm{pre}}=\{2\}$. If firm $1$ acquires firm $2$, then $O_1^{\mathrm{post}}=\{1,2\}$ and $O_2^{\mathrm{post}}=\emptyset$, with all other portfolios unchanged.

\section{Equilibrium Characterization}
Positive definiteness of $\mathbf I-2\mathbf G$ implies that each firm's joint profit is strictly concave in its own prices whenever its portfolio is nonempty.\footnote{For any $f$ with $O_f\neq\emptyset$, the Hessian of $\Pi_f$ with respect to $(p_i)_{i\in O_f}$ is the negative of the positive-definite principal submatrix of $\mathbf I-2\mathbf G$ indexed by $O_f$.}
A feasible price profile is thus a Nash equilibrium if and only if it satisfies all firms' first-order conditions.
I express these conditions as a linear system on an ownership-adjusted demand network.

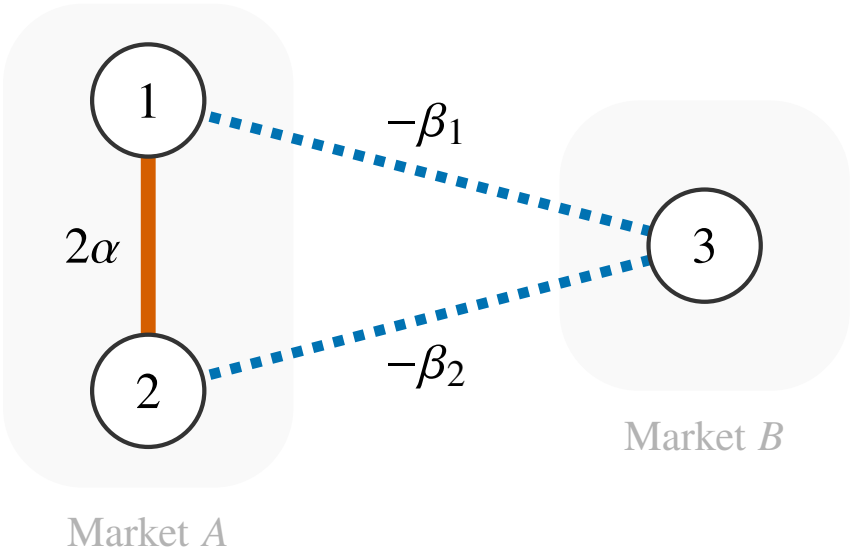
\begin{figure}[H]
\centering
\begin{tikzpicture}[scale=0.8,transform shape,baseline=(current bounding box.center)]
\definecolor{cbOrange}{RGB}{213,94,0}
\definecolor{cbBlue}{RGB}{0,114,178}
\tikzset{
prodnode/.style={circle,draw=black!80,thick,fill=white,minimum size=2.2em,inner sep=0pt,font=\bfseries},
marketlabel/.style={font=\footnotesize,color=gray!60,anchor=north}
}

\node[anchor=east,transform shape=false] at (-4.8,0) {
$
\mathbf V
=
\begin{pmatrix}
0 & 2\alpha & -\beta_{1}\\
2\alpha & 0 & -\beta_{2}\\
-\beta_{1} & -\beta_{2} & 0
\end{pmatrix}
$
};

\fill[gray!5,rounded corners=15pt] (-3.5,-2.0) rectangle (-1.1,2.0);
\node[marketlabel] at (-2.3,-2.1) {Market $A$};

\fill[gray!5,rounded corners=15pt] (1.1,-1.2) rectangle (3.5,1.2);
\node[marketlabel] at (2.3,-1.3) {Market $B$};

\coordinate (one) at (-2.3,1.2);
\coordinate (two) at (-2.3,-1.2);
\coordinate (three) at (2.3,0);

\draw[draw=cbOrange,line width=2.8pt] (one) -- (two);
\draw[draw=cbBlue,dotted,line width=2.0pt] (one) -- (three);
\draw[draw=cbBlue,dotted,line width=2.0pt] (two) -- (three);

\node[left=2pt,text=black] at (-2.3,0) {$2\alpha$};
\node[above=2pt,text=black] at (0,0.6) {$-\beta_{1}$};
\node[below=2pt,text=black] at (0,-0.6) {$-\beta_{2}$};

\node[prodnode] at (one) {$1$};
\node[prodnode] at (two) {$2$};
\node[prodnode] at (three) {$3$};

\end{tikzpicture}
\caption{The virtual demand network for the example in Figure~\ref{fig:balanced_market} when one firm owns products $1$ and $2$ and another owns product $3$. The thicker substitution link $1$--$2$ reflects its increased weight under common ownership.}\label{fig:balanced_market_virtual}
\end{figure}

Let $\mu_i\equiv p_i-c_i$ denote product $i$'s markup. For each firm $f\in M$ and its product $i\in O_f$, the first-order condition is
\begin{equation}
0
=
\frac{\partial \Pi_f(\mathbf p,\mathcal O)}{\partial p_i}
=
q_i-\frac{1}{2}\mu_i
+\sum_{j\in O_f\setminus\{i\}}g_{ji}\mu_j.
\label{equationFOC}
\end{equation}
The final sum captures the effect of changing $p_i$ on demand for the firm's other products, weighted by their markups. Substituting \eqref{eq:demand} and $p_j=c_j+\mu_j$ into \eqref{equationFOC} gives
\begin{equation}
\mu_i
-\sum_{j\neq i}g_{ij}\mu_j
-\sum_{j\in O_f\setminus\{i\}}g_{ji}\mu_j
=
\theta_i-\frac{1}{2}c_i+\sum_{j\neq i}g_{ij}c_j.
\label{equation:simplifiedFOC}
\end{equation}
Define the \textit{virtual demand network} $\mathbf V\equiv[v_{ij}]$ induced by $\mathcal O$ to combine the two sums on the left-hand side as $-\sum_{j\neq i}v_{ij}\mu_j$. 
Set $v_{ii}=0$ and, for distinct $i,j\in N$,
\[
v_{ij}
=
\begin{cases}
g_{ij}+g_{ji}, & \text{if } i,j\in O_f \text{ for some } f\in M,\\
g_{ij}, & \text{otherwise.}
\end{cases}
\]
Relative to $\mathbf G$, the virtual demand network doubles the weight of each link between co-owned products and leaves all other links unchanged.
Figure~\ref{fig:balanced_market_virtual} illustrates this construction for the balanced network in Figure~\ref{fig:balanced_market} when products $1$ and $2$ are under common ownership.

Define the markup vector $\boldsymbol\mu\equiv(\mu_1,\dots,\mu_n)^\top=\mathbf p-\mathbf c$ and the vector of markup shifters $\mathbf s\equiv\boldsymbol\theta-\frac{1}{2}(\mathbf I-2\mathbf G)\mathbf c$.
Stacking \eqref{equation:simplifiedFOC} across products yields the markup system
\[
(\mathbf I-\mathbf V)\boldsymbol\mu=\mathbf s.
\]
The ownership structure enters this system only through $\mathbf V$.
I call $\mathbf L(\mathbf V)\equiv(\mathbf I-\mathbf V)^{-1}$ the \textit{markup multiplier matrix}.\footnote{Ordering products by portfolios makes $\mathbf I-2(\mathbf V-\mathbf G)$ block diagonal, with blocks $(\mathbf I-2\mathbf G)_{O_fO_f}$ for nonempty portfolios $O_f$. Each block is positive definite as a principal submatrix of $\mathbf I-2\mathbf G$. Since $2(\mathbf I-\mathbf V)=(\mathbf I-2\mathbf G)+[\mathbf I-2(\mathbf V-\mathbf G)]$, $\mathbf I-\mathbf V$ is positive definite and hence invertible for every ownership structure $\mathcal O$.}

\begin{prop}[]\label{proposition:eqm}
A Nash equilibrium exists if and only if the price profile $\mathbf c+\mathbf L(\mathbf V)\mathbf s$ is feasible.
When an equilibrium exists, it is unique, and the equilibrium markup vector is
\[
\boldsymbol\mu^*=\mathbf L(\mathbf V)\mathbf s.
\]
\end{prop}

The markup multiplier matrix $\mathbf L(\mathbf V)$ maps the markup shifters $\mathbf s$ into equilibrium markups, incorporating feedback through the virtual demand network.
Each entry $\ell_{ij}(\mathbf V)$ measures the total equilibrium response of product $i$'s markup to a marginal increase in product $j$'s markup shifter.
Because $\mathbf V$ is signed, its cross-product multipliers need not be nonnegative.
An increase in a single markup shifter can raise some equilibrium markups and lower others.

Throughout, I restrict attention to primitives for which a Nash equilibrium exists.
Section~1 of the Online Appendix provides a sufficient condition for equilibrium existence.
Despite the positivity of equilibrium prices and quantities, markups may be negative because a firm may optimally price one product below marginal cost to stimulate demand for complementary products in its portfolio.

\subsection{Shock-Propagation Representation of Markup Changes}

The network representation translates the ownership component of a merger into changes in the link weights of the virtual demand network. 
Let $\mathbf V^{\mathrm{pre}}$ and $\mathbf V^{\mathrm{post}}$ denote the virtual demand networks induced by the pre- and post-merger ownership structures $\mathcal O^{\mathrm{pre}}$ and $\mathcal O^{\mathrm{post}}$, respectively.
Define the network update by $\Delta\mathbf V\equiv\mathbf V^{\mathrm{post}}-\mathbf V^{\mathrm{pre}}$, where $\delta_{ij}\equiv v_{ij}^{\mathrm{post}}-v_{ij}^{\mathrm{pre}}$ denotes its $(i,j)$ entry.
I write $\Delta\boldsymbol\mu\equiv\boldsymbol\mu^{\mathrm{post}}-\boldsymbol\mu^{\mathrm{pre}}$ and $\Delta\mathbf s\equiv\mathbf s^{\mathrm{post}}-\mathbf s^{\mathrm{pre}}$ for the vectors of merger-induced changes in equilibrium markups and markup shifters, respectively.

The next result represents merger-induced markup changes as local shifts in pricing incentives propagated through the pre-merger virtual demand network.

\begin{prop}[]\label{prop:merger_reduced}
The merger-induced change in equilibrium markups is given by
\begin{align}
\Delta\boldsymbol\mu
&=
\mathbf L(\mathbf V^{\mathrm{pre}})
\left(
\Delta\mathbf V\boldsymbol\mu^{\mathrm{post}}
+
\Delta\mathbf s
\right).
\label{eq:merger_propagation}
\end{align}
\end{prop}

The term $\Delta\mathbf V\boldsymbol\mu^{\mathrm{post}}$ captures local shifts in pricing incentives due to changes in ownership.
For a newly internalized link $i$--$j$, common ownership introduces additional pricing pressures $\delta_{ij}\mu_j^{\mathrm{post}}$ at product $i$ and $\delta_{ji}\mu_i^{\mathrm{post}}$ at product $j$.
When both post-merger markups are positive, internalizing substitution creates upward pricing pressure at both products, whereas internalizing complementarity creates downward pressure.
These ownership-induced shifts, together with those arising from changes in marginal costs, propagate through the pre-merger virtual demand network via the multiplier $\mathbf L(\mathbf V^{\mathrm{pre}})$.

The shock-propagation representation can be expressed in terms of the pricing pressures and pass-through rates studied by \citet{JaffeWeyl2013}.
Consider an elementary merger between two single-product firms selling products $i$ and $j$, with $\Delta\mathbf s=0$.
The diversion ratios are $D_{ij}=D_{ji}=2g_{ij}$.
At fixed prices, a unit increase in $c_i$ shifts only the first-order condition for product $i$, by $1/2$, so that the pre-merger cost pass-through rate is $\partial p_k^{\mathrm{pre}}/\partial c_i=\ell_{ki}(\mathbf V^{\mathrm{pre}})/2$.
Equation~\eqref{eq:merger_propagation} thus expresses markup changes as the pre-merger cost pass-through of pricing pressures evaluated at post-merger markups:
\begin{equation}\label{eq:merger_passthrough}
\Delta\mu_k
=
\underbrace{
\begin{pmatrix}
\displaystyle\frac{\partial p_k^{\mathrm{pre}}}{\partial c_i}
&
\displaystyle\frac{\partial p_k^{\mathrm{pre}}}{\partial c_j}
\end{pmatrix}
}_{\text{Pre-merger cost pass-through}}
\underbrace{
\begin{pmatrix}
D_{ij}\mu_j^{\mathrm{post}}\\
D_{ji}\mu_i^{\mathrm{post}}
\end{pmatrix}
}_{\text{Pricing pressures}}.
\end{equation}

This representation reduces the dimension of the linear system to be solved from the total number of products to the number of insider products.
For an elementary merger, setting $k=i,j$ in \eqref{eq:merger_passthrough} yields a system of two linear equations in two unknowns: the insiders' post-merger markups.
Once this system is solved, each outsider's markup change can be recovered using its two markup multipliers with the insiders.
The next section exploits this reduction to characterize the equilibrium markup effects.

The representation also clarifies how the signs of demand links govern the propagation of pricing shocks.
In balanced networks, the markup multipliers inherit the sign structure of the demand network.

\begin{lemma}[]\label{lem:balanced-multipliers}
Suppose $\mathbf G$ is balanced.
For any ownership structure $\mathcal O$, $\ell_{ij}(\mathbf V)>0$ if products $i$ and $j$ belong to the same market and $\ell_{ij}(\mathbf V)<0$ if they belong to different markets.
\end{lemma}

Together with Proposition~\ref{prop:merger_reduced}, this lemma implies that a local pricing shock moves markups in the direction of the shock within its market of origin and in the opposite direction in the complementary market.

\section{Main Results}\label{subsec:merger-decomposition}
This section shows how mergers of substitutes and complements affect equilibrium markups and consumer surplus.
This section isolates the ownership effect by holding marginal costs fixed, i.e., $\Delta\mathbf s=\mathbf 0$.
Section~\ref{section:foreclosure_effects} extends the analysis to allow for merger-induced cost changes.

\subsection{Insider Markup Effects}
Let $S$ denote the set of insiders.
I first characterize their markup changes, from which those of the outsiders can be recovered using the pre-merger virtual demand network.\footnote{
Let $T\equiv N\setminus S$ denote the set of outsiders.
When $T\neq\emptyset$, subtracting the pre- and post-merger equilibrium conditions for outsiders gives
\[
\Delta\boldsymbol\mu_T
=
\left(\mathbf I_T-\mathbf V_{TT}^{\mathrm{pre}}\right)^{-1}
\mathbf V_{TS}^{\mathrm{pre}}
\Delta\boldsymbol\mu_S,
\]
since all virtual links involving outsiders remain unchanged.
The subscripts denote the corresponding subvectors and matrix blocks.}

The insiders' markup changes admit a particularly simple characterization for an elementary merger with $S=\{1,2\}$.
To simplify notation, write $\ell_{ij}^{\mathrm{pre}}\equiv\ell_{ij}(\mathbf V^{\mathrm{pre}})$.
For $h\in\{\mathrm{pre},\mathrm{post}\}$ and $i\in\{1,2\}$, define the normalized markup by $\widetilde{\mu}_i^h\equiv\mu_i^h/\sqrt{\ell_{ii}^{\mathrm{pre}}}$.
Since $\ell_{ii}^{\mathrm{pre}}>0$, this normalization preserves the sign of each insider's markup change.
Write $\Delta\widetilde{\mu}_i\equiv\widetilde{\mu}_i^{\mathrm{post}}-\widetilde{\mu}_i^{\mathrm{pre}}$ for the change in normalized markup.
Proposition~\ref{prop:merger_reduced} then implies
\begin{equation}
\label{eq:normalized-insider-system}
\begin{pmatrix}
\Delta\widetilde{\mu}_1\\
\Delta\widetilde{\mu}_2
\end{pmatrix}
=
g_{12}
\begin{pmatrix}
\ell_{12}^{\mathrm{pre}}
&
\sqrt{\ell_{11}^{\mathrm{pre}}\ell_{22}^{\mathrm{pre}}}
\\
\sqrt{\ell_{11}^{\mathrm{pre}}\ell_{22}^{\mathrm{pre}}}
&
\ell_{12}^{\mathrm{pre}}
\end{pmatrix}
\begin{pmatrix}
\widetilde{\mu}_1^{\mathrm{post}}\\
\widetilde{\mu}_2^{\mathrm{post}}
\end{pmatrix}.
\end{equation}
Because the normalized propagation matrix is symmetric with equal diagonal entries, the insiders' normalized markup changes decompose into \emph{common} and \emph{relative} components.

\begin{prop}[]
\label{prop:spectral_elementary_merger}
Consider an elementary merger with $S=\{1,2\}$.
For either insider $i\in S$, the normalized markup change decomposes as
\begin{equation}
\label{eq:insider-decomposition}
\Delta\widetilde{\mu}_i
=
\underbrace{
(\lambda_+-1)
\frac{
\widetilde{\mu}_i^{\mathrm{pre}}
+
\widetilde{\mu}_j^{\mathrm{pre}}
}{2}
}_{\text{common component}}
+
\underbrace{
(\lambda_--1)
\frac{
\widetilde{\mu}_i^{\mathrm{pre}}
-
\widetilde{\mu}_j^{\mathrm{pre}}
}{2}
}_{\text{relative component}},
\end{equation}
where $j$ denotes the other insider and
\[
\lambda_\pm
\equiv
\frac{1}{
1-g_{12}
\left(
\ell_{12}^{\mathrm{pre}}
\pm
\sqrt{\ell_{11}^{\mathrm{pre}}\ell_{22}^{\mathrm{pre}}}
\right)
}.
\]
\end{prop}
For a merger of substitutes, the common component is positive for both insiders, raising their average normalized markup.
If their pre-merger normalized markups differ, the relative component is positive for the insider with the lower markup and negative for the other, narrowing the gap.
For a merger of complements, the signs of both components are reversed: the average falls and any initial gap widens.\footnote{For substitutes, $0<\lambda_-<1<\lambda_+$. For complements, $0<\lambda_+<1<\lambda_-$.}

The relative component has a simple interpretation when normalization preserves the ranking of pre-merger markups.
Suppose product $1$ has the higher pre-merger markup.
At pre-merger prices, the merged firm has a stronger incentive to adjust the price of product $2$.
Under substitution, raising its price diverts demand toward the higher-markup product $1$.
Under complementarity, lowering its price stimulates demand for that product.
In both cases, the relative component reinforces the common component at product $2$ but opposes it at product $1$.

Proposition~\ref{prop:spectral_elementary_merger} implies that the two insiders' markups move in opposite directions precisely when the relative component dominates the common component in absolute value.

\begin{cor}[]
\label{cor:sign-insider-effects}
Suppose $g_{12}\neq0$ and $\widetilde{\mu}_1^{\mathrm{pre}}>\widetilde{\mu}_2^{\mathrm{pre}}$.
The two insiders' markup changes have opposite signs if and only if
\begin{align}
\frac{
\widetilde{\mu}_1^{\mathrm{pre}}
-
\widetilde{\mu}_2^{\mathrm{pre}}
}{
\widetilde{\mu}_1^{\mathrm{pre}}
+
\widetilde{\mu}_2^{\mathrm{pre}}
}
&>
\frac{
\lvert\lambda_+-1\rvert
}{
\lvert\lambda_--1\rvert
}.
\label{eq:insider-reversal}
\end{align}
\end{cor}

With the pre-merger network and the insiders' average normalized markup held fixed, a wider gap between their initial normalized markups raises the left-hand side of \eqref{eq:insider-reversal}.
When the relative component dominates, product $1$'s markup falls after a merger of substitutes or rises after a merger of complements.
The next two examples illustrate these sign reversals.

\begin{ex}[Sign reversal in a balanced network]
\label{ex:two-by-two-opposite-sign}
Consider the three-product balanced network in Figure~\ref{fig:balanced_market} with $A=\{1,2\}$ and $B=\{3\}$.
All products are initially separately owned, and two complements, $1$ and $3$, merge.\footnote{By Lemma~\ref{lem:balanced-multipliers} and Proposition~\ref{prop:merger_reduced}, an elementary merger between substitutes in a balanced network raises both insider markups when marginal costs are unchanged.}

Define two thresholds for the pre-merger markup ratio $\mu_1^{\mathrm{pre}}/\mu_3^{\mathrm{pre}}$:
\[
\underline r
\equiv
\frac{2\beta_1+\alpha\beta_2}{1-\alpha^2},
\qquad
\overline r
\equiv
\frac{1-\beta_2^2}{2\beta_1+\alpha\beta_2}.
\]
Positive definiteness of $\mathbf I-2\mathbf G$ implies $0<\underline r<\overline r$.
Corollary~\ref{cor:sign-insider-effects} gives the sign pattern in Table~\ref{tab:balanced-complement-signs}.

\begin{table}[H]
\centering
\caption{Signs of insider markup changes by the pre-merger markup ratio.}
\label{tab:balanced-complement-signs}
\begingroup
\setlength{\tabcolsep}{18pt}
\renewcommand{\arraystretch}{1.15}
\begin{tabular}{@{}cccc@{}}
\toprule
$\displaystyle
\mu_1^{\mathrm{pre}}/\mu_3^{\mathrm{pre}}$
&
$<\underline r$
&
$\in(\underline r,\overline r)$
&
$>\overline r$
\\
\midrule
$\Delta\mu_1$ & $-$ & $-$ & $+$ \\
$\Delta\mu_3$ & $+$ & $-$ & $-$ \\
\bottomrule
\end{tabular}
\endgroup
\end{table}

Below $\underline r$, the merged firm cuts product $1$'s price to stimulate demand for the higher-markup product $3$.
Product $2$'s price also falls.
Both price reductions increase demand for product $3$, supporting a higher price for it.

Above $\overline r$, the merged firm cuts product $3$'s price to stimulate demand for the higher-markup product $1$.
The price cut also increases demand for product $2$, whose owner responds by raising its price.
This price increase shifts demand toward product $1$, supporting a higher price for it.\hfill \(\lozenge\)
\end{ex}

\begin{ex}[Sign reversal in a system-component network]
\label{ex:system-component-substitute-reversal}
In the three-product system-component network in Figure~\ref{fig:system_component_network}, product $1$ is the complete offering and products $2$ and $3$ are its two components.
All products are initially separately owned, and two substitutes, $1$ and $2$, merge.

If $\alpha_2\beta\leq2\alpha_1$, the indirect effect through product $3$ is too weak to overturn the direct upward pricing pressure, and both insider markups rise.
Suppose instead that $\alpha_2\beta>2\alpha_1$ and define two thresholds for the pre-merger markup ratio $\mu_1^{\mathrm{pre}}/\mu_2^{\mathrm{pre}}$:
\[
\underline s
\equiv
\frac{\alpha_2\beta-2\alpha_1}{1-\alpha_2^2},
\qquad
\overline s
\equiv
\frac{1-\beta^2}{\alpha_2\beta-2\alpha_1}.
\]
Positive definiteness of $\mathbf I-2\mathbf G$ implies $0<\underline s<\overline s$.
Corollary~\ref{cor:sign-insider-effects} gives the sign pattern in Table~\ref{tab:system-component-substitute-signs}.

\begin{table}[H]
\centering
\caption{Signs of insider markup changes when $\alpha_2\beta>2\alpha_1$.}
\label{tab:system-component-substitute-signs}
\begingroup
\setlength{\tabcolsep}{18pt}
\renewcommand{\arraystretch}{1.15}
\begin{tabular}{@{}cccc@{}}
\toprule
$\displaystyle
\mu_1^{\mathrm{pre}}/\mu_2^{\mathrm{pre}}$
&
$<\underline s$
&
$\in(\underline s,\overline s)$
&
$>\overline s$
\\
\midrule
$\Delta\mu_1$ & $+$ & $+$ & $-$ \\
$\Delta\mu_2$ & $-$ & $+$ & $+$ \\
\bottomrule
\end{tabular}
\endgroup
\end{table}

Below $\underline s$, the merged firm raises product $1$'s price to divert demand toward product $2$.
The price of substitute product $3$ also rises, reducing demand for its complement, product $2$.
The latter indirect effect outweighs the direct upward pricing pressure on product $2$.

Above $\overline s$, the merged firm instead raises product $2$'s price to divert demand toward product $1$.
The price of complementary product $3$ falls, reducing demand for its substitute, product $1$.
Again, the indirect effect outweighs the direct upward pricing pressure.\hfill \(\lozenge\)
\end{ex}

\subsection{Aggregate Markup Effects}
\label{subsec:aggregate-markup-effects}
Suppose $\mathbf G$ is balanced with market partition $\{A,B\}$, and consider a portfolio merger within market $A$ (i.e., $S\subseteq A$).
The merger generates upward pricing pressure in $A$ and induces downward pressure in $B$, which in turn reinforces the upward pressure in $A$.
The strength of this propagation depends not only on the magnitudes of cross-market links but also on their allocation across products.

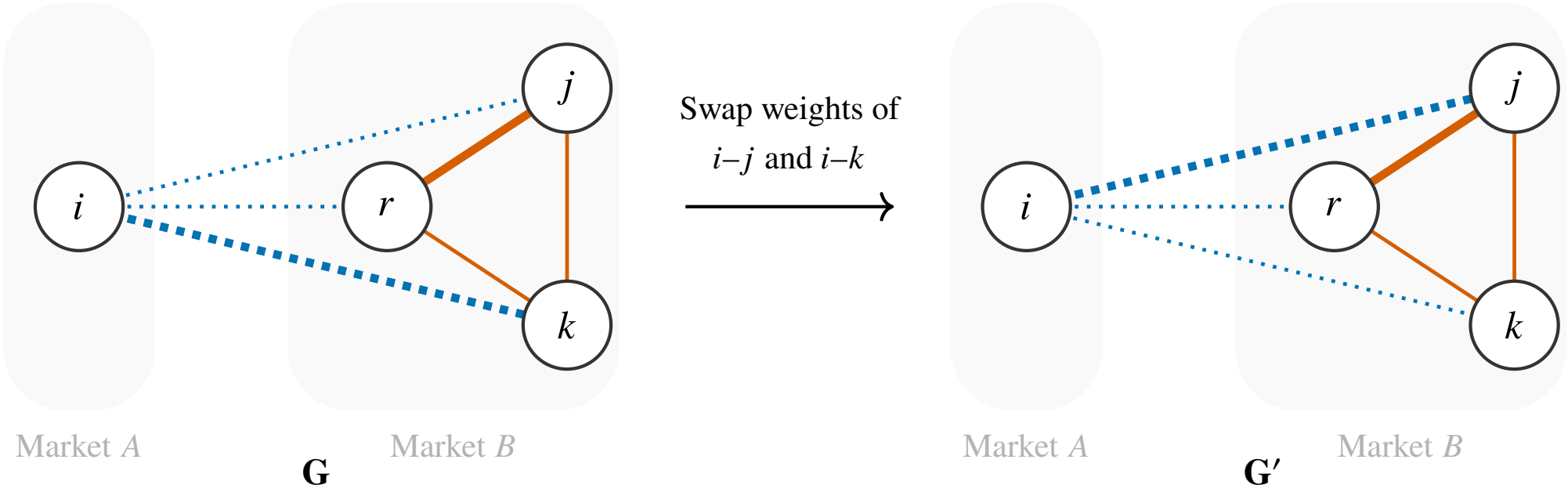
\begin{figure}[H]
\centering
\begin{tikzpicture}[scale=0.80,transform shape,baseline=(current bounding box.center)]
\definecolor{cbOrange}{RGB}{213,94,0}
\definecolor{cbBlue}{RGB}{0,114,178}
\tikzset{
prodnode/.style={circle,draw=black!80,thick,fill=white,minimum size=2.2em,inner sep=0pt,font=\bfseries},
marketbox/.style={fill=gray!5,rounded corners=15pt},
marketlabel/.style={font=\footnotesize,color=gray!60,anchor=north},
weak/.style={line width=0.9pt},
strong/.style={line width=2.0pt},
substitute/.style={cbOrange},
complement/.style={cbBlue,dotted}
}

\foreach \offset/\panel/\ijwidth/\ikwidth in {0/L/0.9/2.0,10.0/R/2.0/0.9}{
\begin{scope}[xshift=\offset cm]
\fill[marketbox] (-3.3,-2.15) rectangle (-1.7,2.15);
\fill[marketbox] (-0.3,-2.15) rectangle (3.2,2.15);
\node[marketlabel] at (-2.5,-2.25) {Market $A$};
\node[marketlabel] at (1.45,-2.25) {Market $B$};

\coordinate (ic\panel) at (-2.5,0);
\coordinate (rc\panel) at (0.75,0);
\coordinate (jc\panel) at (2.65,1.25);
\coordinate (kc\panel) at (2.65,-1.25);

\draw[complement,weak] (ic\panel) -- (rc\panel);
\draw[complement,line width=\ijwidth pt] (ic\panel) -- (jc\panel);
\draw[complement,line width=\ikwidth pt] (ic\panel) -- (kc\panel);
\draw[substitute,strong] (rc\panel) -- (jc\panel);
\draw[substitute,weak] (rc\panel) -- (kc\panel);
\draw[substitute,weak] (jc\panel) -- (kc\panel);

\node[prodnode] at (ic\panel) {$i$};
\node[prodnode] at (rc\panel) {$r$};
\node[prodnode] at (jc\panel) {$j$};
\node[prodnode] at (kc\panel) {$k$};
\end{scope}
}

\draw[->,line width=0.8pt] (3.90,0) -- (6.10,0);
\node[font=\footnotesize,align=center,anchor=south] at (5.00,0.18) {Swap weights of\\$i$--$j$ and $i$--$k$};
\node[font=\small] at (0,-2.8) {$\mathbf G$};
\node[font=\small] at (10.0,-2.8) {$\mathbf G'$};
\end{tikzpicture}
\caption{Reallocation of complementarity link weights. Thicker links indicate stronger interactions.}
\label{fig:joint-sorting-intuition}
\end{figure}

Figure~\ref{fig:joint-sorting-intuition} illustrates the effect of link allocation.
Suppose upward pricing pressure originates at product $i\in A$.
Among products $j,k,r\in B$, product $j$ has the stronger substitution link with $r$, but product $k$ has the stronger complementarity link with $i$.
Swapping the weights of $i$--$j$ and $i$--$k$ aligns the two stronger links at product $j$ in $\mathbf G'$.
A given price increase at $i$ now exerts greater downward pressure on $j$, whose price changes have a stronger effect on $r$ than those of $k$.
Such alignment can amplify propagation within $B$ and feedback into $A$.
The following definition extends this alignment to all common neighbors of $j$ and $k$.

\begin{define}[]
\label{def:joint-sorting}
Fix distinct products $j,k\in B$.
A \emph{joint sorting} of $j$ and $k$ transforms a demand network $\mathbf G$ into $\mathbf G'$ by setting, for each $i\in N\setminus\{j,k\}$,
\[
|g'_{ji}|=|g'_{ij}|=\max\{|g_{ji}|,|g_{ki}|\},
\qquad
|g'_{ki}|=|g'_{ik}|=\min\{|g_{ji}|,|g_{ki}|\},
\]
preserving the signs of the affected links and leaving all other entries unchanged.
The sorting is \emph{strict} if there exist $i,r\notin\{j,k\}$ such that $|g_{ji}|<|g_{ki}|$ and $|g_{jr}|>|g_{kr}|$.
\end{define}

Joint sorting extends the preceding reallocation by sorting both substitution and complementarity links between two products in market $B$, assigning the stronger links to the same product.
It preserves  total cross-market complementarity and total substitution within $B$.

For each market $H\in\{A,B\}$, let $\ell_i^H(\mathbf V)\equiv\sum_{r\in H}\ell_{ri}(\mathbf V)$ denote the aggregate markup multiplier from product $i$ to market $H$.
Joint sorting of $\mathbf G$ induces joint sorting of $\mathbf V$ when $j$ and $k$ are owned by the same firm or by two single-product firms.\footnote{In general, this correspondence need not hold because the two links being sorted may receive different ownership adjustments.}
The next lemma shows that joint sorting then amplifies aggregate propagation from any product in $A$ to both markets.

\begin{lemma}[]
\label{lem:joint-sorting-feedback}
Suppose $\mathbf G'$ is obtained from $\mathbf G$ by jointly sorting products $j,k\in B$, and let $\mathbf V$ and $\mathbf V'$ denote the corresponding virtual demand networks.
If $j$ and $k$ are owned by the same firm or by two single-product firms, then for every $i\in A$ and $H\in\{A,B\}$,
\[
|\ell_i^H(\mathbf V')|
\geq
|\ell_i^H(\mathbf V)|.
\]
The inequalities are strict if the sorting is strict.
\end{lemma}

Consider the same portfolio merger within market $A$ under demand networks $\mathbf G$ and $\mathbf G'$.
Let $\Delta\mu_H\equiv\sum_{r\in H}\Delta\mu_r$ denote the aggregate markup change in market $H$, and let $\boldsymbol\mu'$ denote the equilibrium markup vector under $\mathbf G'$.
The next proposition shows how joint sorting can amplify aggregate markup effects in both markets.

\begin{prop}[]
\label{prop:joint-sorting-markups}
Suppose $\mathbf G'$ is obtained from $\mathbf G$ by jointly sorting two products in $B$ owned by the same firm or by two single-product firms.
If $\mu_i'^{\mathrm{pre}}\geq\mu_i^{\mathrm{pre}}$ for every insider $i\in S$, then
\[
\Delta\mu_A'\geq\Delta\mu_A>0
\qquad\text{and}\qquad
\Delta\mu_B'\leq\Delta\mu_B<0.
\]
Both weak inequalities become strict if the sorting is strict.
\end{prop}

The proposition highlights the importance of demand structure in the complementary market for assessing a merger within the focal market.
Aligning stronger cross-market complementarity with stronger substitution within $B$ amplifies both the aggregate price increase in $A$ and the aggregate price reduction in $B$, provided that joint sorting does not lower any insider's pre-merger price.\footnote{Joint sorting can lower an insider's pre-merger price. Evaluated at pre-merger prices under $\mathbf G$, shifting complementarity from a lower-priced to a higher-priced product reduces the insider's demand and creates downward pricing pressure, which may outweigh the subsequent network feedback.}
These effects arise without any change in total cross-market complementarity or total substitution within $B$.
The following example illustrates the magnitude of these effects.

\begin{ex}[Quantitative effects of joint sorting]
\label{ex:joint-sorting-magnitude}
There are five products with $A=\{1,2\}$ and $B=\{3,4,5\}$.
All products are initially owned by separate firms, and products $1$ and $2$ merge.
Let $c_i=4$ for every product $i$ and $\boldsymbol\theta=(3.10,3.10,3.95,2.05,3.00)^\top$.

Figure~\ref{fig:joint-sorting-magnitude} shows two demand networks that differ by a joint sorting of products $3$ and $5$.
All link magnitudes are either $0.2$ or $0.01$.
In $\mathbf G$, the stronger complementarity links are $1$--$3$ and $2$--$5$, and the stronger substitution link from product $4$ is $4$--$5$.
Joint sorting concentrates all three stronger links at product $3$, leaving the corresponding weaker links at product $5$.

\begin{figure}[H]
\centering
\begin{tikzpicture}[scale=0.8,transform shape,baseline=(current bounding box.center)]
\definecolor{cbOrange}{RGB}{213,94,0}
\definecolor{cbBlue}{RGB}{0,114,178}
\tikzset{
prodnode/.style={circle,draw=black!80,thick,fill=white,minimum size=2.2em,inner sep=0pt,font=\bfseries},
marketbox/.style={fill=gray!5,rounded corners=15pt},
marketlabel/.style={font=\footnotesize,color=gray!60,anchor=north}
}
\foreach \offset/\panel/\upperwidth/\lowerwidth in {0/L/0.9/2.0,9.6/R/2.0/0.9}{
\begin{scope}[xshift=\offset cm]
\fill[marketbox] (-3.3,-2.15) rectangle (-1.7,2.15);
\fill[marketbox] (-0.3,-2.15) rectangle (3.2,2.15);
\node[marketlabel] at (-2.5,-2.25) {Market $A$};
\node[marketlabel] at (1.45,-2.25) {Market $B$};
\coordinate (onec\panel) at (-2.5,0.95);
\coordinate (twoc\panel) at (-2.5,-0.95);
\coordinate (fourc\panel) at (0.75,0);
\coordinate (threec\panel) at (2.65,1.25);
\coordinate (fivec\panel) at (2.65,-1.25);
\draw[cbBlue,dotted,line width=0.9pt] (onec\panel) -- (fourc\panel);
\draw[cbBlue,dotted,line width=0.9pt] (twoc\panel) -- (fourc\panel);
\draw[cbBlue,dotted,line width=2.0pt] (onec\panel) -- (threec\panel);
\draw[cbBlue,dotted,line width=\upperwidth pt] (twoc\panel) .. controls (-0.65,-0.20) and (0.80,0.95) .. (threec\panel);
\draw[cbBlue,dotted,line width=0.9pt] (onec\panel) .. controls (-0.65,0.20) and (0.80,-0.95) .. (fivec\panel);
\draw[cbBlue,dotted,line width=\lowerwidth pt] (twoc\panel) -- (fivec\panel);
\draw[cbOrange,line width=2.0pt] (onec\panel) -- (twoc\panel);
\draw[cbOrange,line width=0.9pt] (threec\panel) -- (fivec\panel);
\draw[cbOrange,line width=\upperwidth pt] (fourc\panel) -- (threec\panel);
\draw[cbOrange,line width=\lowerwidth pt] (fourc\panel) -- (fivec\panel);
\node[prodnode] at (onec\panel) {$1$};
\node[prodnode] at (twoc\panel) {$2$};
\node[prodnode] at (fourc\panel) {$4$};
\node[prodnode] at (threec\panel) {$3$};
\node[prodnode] at (fivec\panel) {$5$};
\end{scope}
}
\draw[->,line width=0.8pt] (3.65,0) -- (5.95,0);
\node[font=\footnotesize,anchor=south] at (4.80,0.18) {Joint sorting of $3$ and $5$};
\node[font=\large] at (0,-2.8) {$\mathbf G$};
\node[font=\large] at (9.6,-2.8) {$\mathbf G'$};
\end{tikzpicture}
\caption{Joint sorting of products $3$ and $5$. Thick links have magnitude $0.2$ and thin links have magnitude $0.01$.}
\label{fig:joint-sorting-magnitude}
\end{figure}
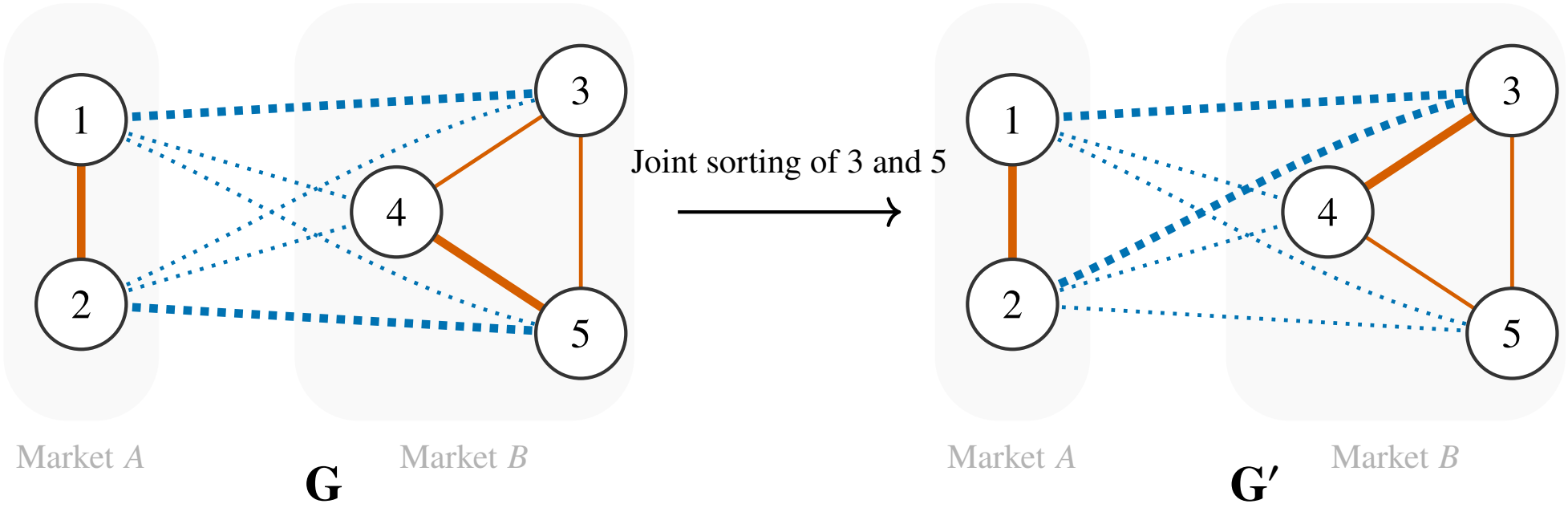

In this example, joint sorting keeps all pre-merger markups unchanged.\footnote{Under the specified primitives, each product has a pre-merger markup of one and a quantity of $1/2$ in both environments. All prices and quantities remain strictly positive after the merger in both environments.}
Table~\ref{tab:joint-sorting-markups} shows that joint sorting amplifies the aggregate markup increase in $A$ by $7.5\%$ and the aggregate markup reduction in $B$ by $17.1\%$.

\begin{table}[H]
\centering
\caption{Aggregate markup effects before and after joint sorting.}
\label{tab:joint-sorting-markups}
\small
\setlength{\tabcolsep}{10pt}
\renewcommand{\arraystretch}{1.05}
\begin{tabular}{@{}lccc@{}}
\toprule
& $\mathbf G$ & $\mathbf G'$ & Change in magnitude (\%)\\
\midrule
$\Delta\mu_A$ & $0.723$ & $0.777$ & $7.5$\\
$\Delta\mu_B$ & $-0.183$ & $-0.214$ & $17.1$\\
\bottomrule
\end{tabular}
\end{table}
Even with identical pre-merger markups and quantities, reallocating a fixed collection of link strengths can substantially alter cross-market markup effects.
\hfill $\lozenge$
\end{ex}

\subsection{Consumer-Surplus Effects}
\label{section:welfare}
Unlike aggregate markup effects, consumer-surplus effects weight each product's price change by its average pre- and post-merger quantity.
The change in consumer-surplus is
\begin{equation}\label{eq:cs-midpoint}
\Delta\mathrm{CS}
=
-\frac12
(\mathbf q^{\mathrm{pre}}+\mathbf q^{\mathrm{post}})^\top
\Delta\boldsymbol\mu.
\end{equation}
Joint sorting need not make the merger more favorable to consumers.
The amplified price increase in the merging market and price reduction in the complementary market have opposing effects on consumer surplus.
For given price changes, the price reductions offset more of the consumer losses when they occur at products with larger average quantities.

I examine how joint sorting affects the consumer surplus effects as pre-merger quantities vary.
Consider again the same portfolio merger within $A$ under a balanced demand network $\mathbf G$ and its counterpart $\mathbf G'$ obtained by jointly sorting products $j,k\in B$, with the stronger links assigned to $j$.
Assume that $j$ and $k$ are owned by the same firm or by two single-product firms.

In addition to sorting their links, I exchange their pre-merger quantities across the two environments.
Fix $q>0$ and consider $0\leq\eta<q$.
For each $\eta$, choose demand intercepts and marginal costs in the two environments so that
\[
(q_j^{\mathrm{pre}},q_k^{\mathrm{pre}})=(q-\eta,q+\eta),
\qquad
(q_j'^{\mathrm{pre}},q_k'^{\mathrm{pre}})=(q+\eta,q-\eta),
\]
with all other pre-merger quantities identical across environments and independent of $\eta$.\footnote{The admissible range of $\eta$ is restricted to values satisfying all maintained assumptions in both environments.}
At each $\eta$, the two environments have the same distribution of pre-merger quantities.
In the sorted network, product $j$ has both the stronger links and the larger pre-merger quantity.
Increasing $\eta$ widens the quantity gap without changing the pair's total quantity.

The following lemma relates the markup changes at the sorted products to the consumer-surplus effects of joint sorting.
\begin{lemma}[]
\label{lem:sorting-price-reductions}
Under the preceding quantity specification, the markup changes at the jointly sorted products $j$ and $k$ satisfy
\[
\Delta\mu_k'-\Delta\mu_j'
\geq
|\Delta\mu_k-\Delta\mu_j|.
\]
The inequality is strict if the sorting is strict.
\end{lemma}

Joint sorting makes the markup reduction at $j$ at least as large as that at $k$ and widens the gap between the two reductions.
As $\eta$ increases, pre-merger quantity shifts toward product $j$ in the sorted network and toward product $k$ in the original network.
Because of the wider gap, this quantity reallocation makes the merger's consumer-surplus effect more favorable in the sorted network relative to the original network.

\begin{prop}[]
\label{prop:cs-quantity-alignment}
Let $\Delta\mathrm{CS}(\eta; \mathbf G)$ and $\Delta\mathrm{CS}(\eta; \mathbf G')$ denote the merger-induced changes in consumer surplus under $\mathbf G$ and $\mathbf G'$, respectively.
The difference $\Delta\mathrm{CS}(\eta; \mathbf G')-\Delta\mathrm{CS}(\eta; \mathbf G)$ is increasing in $\eta$ over its admissible range and strictly increasing if the sorting is strict.
\end{prop}

The following example shows that joint sorting can increase the consumer-surplus loss when the quantity gap between the sorted products is small but reduce it when the gap is sufficiently large.

\begin{ex}[Joint sorting with quantity alignment]
\label{ex:cs-quantity-alignment}
Return to the five-product networks in Example~\ref{ex:joint-sorting-magnitude}.
Joint sorting of products $3$ and $5$ concentrates the stronger complementarity and substitution links at product $3$.
For $0\leq\eta\leq0.4$, let $(q_3^{\mathrm{pre}},q_5^{\mathrm{pre}})=(1/2-\eta,1/2+\eta)$ under $\mathbf G$ and $(q_3'^{\mathrm{pre}},q_5'^{\mathrm{pre}})=(1/2+\eta,1/2-\eta)$ under $\mathbf G'$.\footnote{Set $c_i=4$ for all $i$ and $q_1^{\mathrm{pre}}=q_2^{\mathrm{pre}}=q_4^{\mathrm{pre}}=1/2$ in both environments. In each environment, set $\theta_i=2q_i^{\mathrm{pre}}+2-\sum_{j\neq i}g_{ij}(2q_j^{\mathrm{pre}}+4)$ using the corresponding network and quantities. All demand intercepts and pre- and post-merger equilibrium prices and quantities are strictly positive for $0\leq\eta\leq0.4$.}
Within each environment, the insiders' pre-merger markups and the merger-induced markup changes are independent of $\eta$.

Table~\ref{tab:cs-quantity-alignment} reports the merger-induced changes in consumer surplus for three values of $\eta$.
\begin{table}[H]
\centering
\caption{Merger-induced changes in consumer surplus.}
\label{tab:cs-quantity-alignment}
\small
\setlength{\tabcolsep}{10pt}
\renewcommand{\arraystretch}{1.05}
\begin{tabular}{@{}lccc@{}}
\toprule
$\eta$ & $\Delta\mathrm{CS}(\eta; \mathbf G)$ & $\Delta\mathrm{CS}(\eta; \mathbf G')$ & Change in magnitude (\%)\\
\midrule
$0$ & $-0.240$ & $-0.256$ & $6.7$\\
$0.2$ & $-0.239$ & $-0.226$ & $-5.7$\\
$0.4$ & $-0.238$ & $-0.195$ & $-18.3$\\
\bottomrule
\end{tabular}
\end{table}

Joint sorting increases the consumer-surplus loss by $6.7\%$ at $\eta=0$ but reduces it by $18.3\%$ at $\eta=0.4$.
As $\eta$ increases, greater weight is placed on the price reduction at product $3$, which experiences the largest price reduction in the sorted network.
The additional consumer gains in $B$ eventually outweigh the additional consumer losses in $A$, reversing the effect of joint sorting on the consumer-surplus loss.
\hfill $\lozenge$
\end{ex}

\subsection{Partially Observed Demand Networks}
An analyst evaluating a merger may have detailed information about demand interactions within individual markets but limited information about cross-market complementarity.
This is particularly relevant when demand estimation is conducted market by market.\footnote{Compared with within-market substitution, cross-market complementarity has received less attention in empirical demand analysis. See \citet{ThomassenEtAl2017} and \citet{Ershov2025}.}
Without full information about cross-market complementarity, the analyst can identify only a range of possible consumer-surplus effects.

The preceding analysis suggests that this range may widen as pre-merger quantities in the complementary market become more concentrated.
Whether stronger complementarity links are assigned to products with larger or smaller quantities then becomes more consequential for consumer surplus.
I formalize this intuition by comparing consumer-surplus bounds across quantity profiles in the complementary market.

Consider a portfolio merger within market $A$ in a balanced network with partition $\{A,B\}$.
The analyst observes the ownership structure, pre-merger quantities, and within-market demand interactions, but not cross-market complementarity.
Write
\[
\mathbf G(\mathbf X)
=
\begin{pmatrix}
\mathbf G_A & -\mathbf X\\
-\mathbf X^\top & \mathbf G_B
\end{pmatrix},
\]
where $\mathbf G_A$ and $\mathbf G_B$ are the observed within-market demand matrices and $\mathbf X$ is the unobserved cross-market complementarity matrix.
The admissible set of complementarity matrices is
\[
\mathcal X
\equiv
\left\{
\mathbf X\in\mathbb R^{|A|\times |B|}:
x_{ij}>0\text{ for all }i\in A,\ j\in B;\
\mathbf I-2\mathbf G(\mathbf X)\succ0
\right\}.
\]
Demand intercepts and marginal costs are unobserved but must support the observed pre-merger quantities and remain unchanged through the merger.

To make the analysis tractable, I impose two restrictions.
The first concerns ownership and within-market demand interactions.
Each firm's portfolio is contained entirely within either $A$ or $B$, and firms' portfolios in market $B$ satisfy a symmetry condition.
Let $m_B$ denote the number of firms in $B$ and $d$ the number of product types in that market.

\begin{define}[Portfolio symmetry]
Market $B$ exhibits \emph{portfolio symmetry} if each firm in $B$ owns one product of each of the $d$ types and the within-market demand matrix, with products ordered by firm and then by type, takes the form
\[
\mathbf G_B
=
\begin{pmatrix}
\mathbf U & \mathbf W & \cdots & \mathbf W\\
\mathbf W & \mathbf U & \cdots & \mathbf W\\
\vdots & \vdots & \ddots & \vdots\\
\mathbf W & \mathbf W & \cdots & \mathbf U
\end{pmatrix},
\]
where $\mathbf U$ and $\mathbf W$ are symmetric $d\times d$ matrices representing demand interactions within and between firms' portfolios, respectively.
\end{define}
Under portfolio symmetry, within-market substitution depends on the product types involved and whether the products are owned by the same firm, but not on firm identity.\footnote{Related symmetric product-line structures appear in \citet{BranderEaton1984} and \citet[Section~6.2]{LinZhou2013}. Here, portfolio symmetry restricts product offerings and within-market demand interactions without requiring equal demand intercepts, marginal costs, or equilibrium quantities across firms.}
For example, suppose each car rental firm offers economy cars (type $1$) and SUVs (type $2$).
In $\mathbf U$, $u_{12}$ measures substitution between economy cars and SUVs offered by the same firm.
In $\mathbf W$, $w_{11}$ and $w_{22}$ measure substitution between vehicles of the same type offered by different firms, and $w_{12}$ measures substitution between different vehicle types offered by different firms.
This symmetry still allows firms to differ substantially in size and in the composition of their sales.

Second, I impose a \textit{uniform admissibility condition} on the observed pre-merger quantities: for every $\mathbf X\in\mathcal X$, there exist demand intercepts and marginal costs that support these quantities in a pre-merger equilibrium and yield a post-merger equilibrium.\footnote{A sufficient condition is $\min_{i\in N}q_i^{\mathrm{pre}}>\frac12\sqrt{\mathbf h^\top\mathbf K^{-1}\mathbf h}$, where $\mathbf h\equiv\Delta\mathbf V\boldsymbol\mu^{\mathrm{pre}}$ and $\mathbf K\equiv\mathbf I-2(\mathbf V^{\mathrm{post}}-\mathbf G)$. Both $\mathbf h$ and $\mathbf K$ are determined by the observed information.}
This condition ensures that the observed quantities impose no further restrictions on $\mathcal X$.

Let $\mathbf Y=[q_{fr}]\in\mathbb R^{m_B\times d}$ denote the pre-merger quantity matrix in market $B$, where $q_{fr}$ is firm $f$'s quantity of product type $r$.
Write $\Delta\mathrm{CS}(\mathbf X;\mathbf Y)$ for the merger-induced change in consumer surplus given $\mathbf X$ and $\mathbf Y$.
Define the consumer-surplus interval by
\[
\mathcal I(\mathbf Y)
\equiv
\left[
\inf_{\mathbf X\in\mathcal X}\Delta\mathrm{CS}(\mathbf X;\mathbf Y),
\quad
\sup_{\mathbf X\in\mathcal X}\Delta\mathrm{CS}(\mathbf X;\mathbf Y)
\right].
\]
A narrower interval allows the analyst to assess the merger's consumer-surplus effect more precisely despite incomplete demand information.

Because firms may differ in both size and product composition, I use multivariate majorization to compare their quantity profiles (see \citealp[Chapter 15]{MarshallOlkinArnold2011}).

\begin{define}[Multivariate majorization]
For two quantity matrices $\mathbf Y$ and $\mathbf Y'$, write $\mathbf Y'\succeq_{\mathrm{maj}}\mathbf Y$ if $\mathbf Y=\mathbf D\mathbf Y'$ for some $m_B\times m_B$ doubly stochastic matrix $\mathbf D$ (i.e., a nonnegative matrix whose rows and columns each sum to one).
\end{define}

When each firm in $B$ owns a single product, the order reduces to standard majorization. With total quantity fixed, $\mathbf Y'\succeq_{\mathrm{maj}}\mathbf Y$ if and only if the total quantity of the $k$ largest firms is at least as large under $\mathbf Y'$ as under $\mathbf Y$ for every $k=1,\ldots,m_B-1$.
Multivariate majorization extends the notion of equalizing firm sizes to multiproduct quantity profiles.
The doubly stochastic matrix averages these profiles across firms, preserving the total quantity of each product type.

\begin{prop}\label{prop:majorization-welfare-intervals}
Suppose portfolio symmetry holds in market $B$ and both $\mathbf Y$ and $\mathbf Y'$ satisfy the uniform admissibility condition.
If $\mathbf Y'\succeq_{\mathrm{maj}}\mathbf Y$, then $\mathcal I(\mathbf Y')\supseteq\mathcal I(\mathbf Y)$.
\end{prop}

Missing information about cross-market complementarity is less consequential for merger assessment when quantities in the complementary market are more evenly distributed across firms.
The following example shows that quantity concentration can determine whether the analyst can identify even the sign of the consumer-surplus effect.

\begin{ex}[Quantity concentration and consumer-surplus bounds]
\label{ex:quantity-profiles-welfare-bounds}
Consider markets $A=\{1,2\}$ and $B=\{3,4,5,6\}$.
Two single-product firms selling products $1$ and $2$ merge.
In $B$, two firms own portfolios $\{3,4\}$ and $\{5,6\}$, with products $3$ and $5$ of type $1$ and products $4$ and $6$ of type $2$.
Set $g_{12}=0.1$ and $\mathbf q^{\mathrm{pre}}_A=(1,1)^\top$.
Within each portfolio in $B$, $g_{34}=g_{56}=0.05$.
Across portfolios, products of the same type are closer substitutes ($g_{35}=g_{46}=0.08$) than products of different types ($g_{36}=g_{45}=0.02$).

Consider three quantity profiles in $B$:
\[
\underbrace{
\begin{pmatrix}
1.25&1.25\\
1.25&1.25
\end{pmatrix}
}_{\text{Equal profiles}},
\qquad
\underbrace{
\begin{pmatrix}
2.25&2.25\\
0.25&0.25
\end{pmatrix}
}_{\text{Unequal firm sizes}},
\qquad
\underbrace{
\begin{pmatrix}
2.25&0.25\\
0.25&2.25
\end{pmatrix}
}_{\text{Product specialization}}.
\]
The latter two profiles strictly majorize the equal-profile benchmark but are incomparable with each other.
All three satisfy the uniform admissibility condition.

Table~\ref{tab:quantity-profiles-welfare-bounds} reports the estimated consumer-surplus bounds.\footnote{The bounds are estimated numerically over the closure of $\mathcal X$, to which the consumer-surplus effect extends continuously.}

\begin{table}[H]
\centering
\caption{Quantity concentration and consumer-surplus intervals.}
\label{tab:quantity-profiles-welfare-bounds}
\small
\setlength{\tabcolsep}{8pt}
\renewcommand{\arraystretch}{1.05}
\begin{tabular}{@{}lccc@{}}
\toprule
Quantity distribution & Lower bound & Upper bound & Width\\
\midrule
Equal profiles & $-0.475$ & $-0.098$ & $0.377$\\
Unequal firm sizes & $-0.535$ & $0.051$ & $0.586$\\
Product specialization & $-0.506$ & $0.027$ & $0.533$\\
\bottomrule
\end{tabular}
\end{table}
The estimated bounds indicate consumer harm when firms have equal quantity profiles but leave even the sign of the consumer-surplus effect undetermined under unequal firm sizes or product specialization.
Notably, product specialization alone widens the interval by approximately $41\%$ despite unchanged overall firm shares.
\hfill $\lozenge$
\end{ex}

Under portfolio symmetry, swapping the cross-market links of two firms interchanges their merger-induced price and quantity changes by product type, leaving those of all other products unchanged.
The two assignments can yield different consumer-surplus effects because the same price changes receive different quantity weights.
Averaging the firms' quantity profiles reduces this difference and makes consumer-surplus effects less sensitive to the allocation of cross-market links.

HHI alone does not determine how tightly the analyst can bound the merger's effect on consumer surplus.
Even with single-product firms, HHI can rank quantity distributions that are incomparable by majorization.
With multiproduct firms, it also overlooks differences in product composition that, as the preceding example shows, can substantially widen the consumer-surplus interval without changing HHI.

\section{Applications}
This section examines three applications to merger analysis: bias from omitting cross-market demand internalization, a limitation of HHI-based merger rankings, and how the size of the complementary market affects the informativeness of demand links.

\subsection{Bias from Omitting Cross-Market Demand Internalization}
In portfolio mergers, analysts may focus on changes in pricing incentives in the focal market and abstract from those in other markets.
In a related empirical analysis, \citet{Ershov2025} study a hypothetical acquisition of Dr Pepper by PepsiCo, which already owns Pepsi and Frito-Lay.
Their findings suggest that ignoring soda--chip complementarity overpredicts the average soda-price increase.
Motivated by their analysis, I characterize when omitting newly internalized cross-market complementarity leads to overprediction or underprediction of merger-induced price changes.\footnote{The counterfactual in \citet{Ershov2025} sets cross-category complementarity to zero in the demand system, removing cross-market interactions from both pre- and post-merger pricing decisions. In contrast, I retain the original demand network and omit only the newly internalized cross-market interactions from the post-merger ownership adjustment.}

Return to the three-product balanced demand network in Example~\ref{ex:two-by-two-opposite-sign}.
Interpret products $1$ and $2$ as Pepsi and Dr Pepper, respectively, in the soda market $A$, and product $3$ as Frito-Lay in the chip market $B$.
Both soda products have a common demand intercept $\theta_A$ and marginal cost $c_A$, whereas Frito-Lay has demand intercept $\theta_B$ and marginal cost $c_B$.

Unlike in the earlier example, PepsiCo initially owns Pepsi and Frito-Lay and acquires Dr Pepper. The acquisition adds internalization of Pepsi--Dr Pepper substitution and Dr Pepper--Frito-Lay complementarity to the existing Pepsi--Frito-Lay internalization. The post-merger virtual network is
\[
\mathbf V^{\mathrm{post}}
=
\mathbf V^{\mathrm{pre}}
+\alpha\mathbf M_{12}
-\beta_2\mathbf M_{23},
\]
where $\mathbf V^{\mathrm{pre}}=\mathbf G-\beta_1\mathbf M_{13}$ and $\mathbf M_{ij}\equiv\mathbf e_i\mathbf e_j^\top+\mathbf e_j\mathbf e_i^\top$ has ones in entries $(i,j)$ and $(j,i)$ and zeros elsewhere.
For simplicity, assume there is no merger-induced cost change.

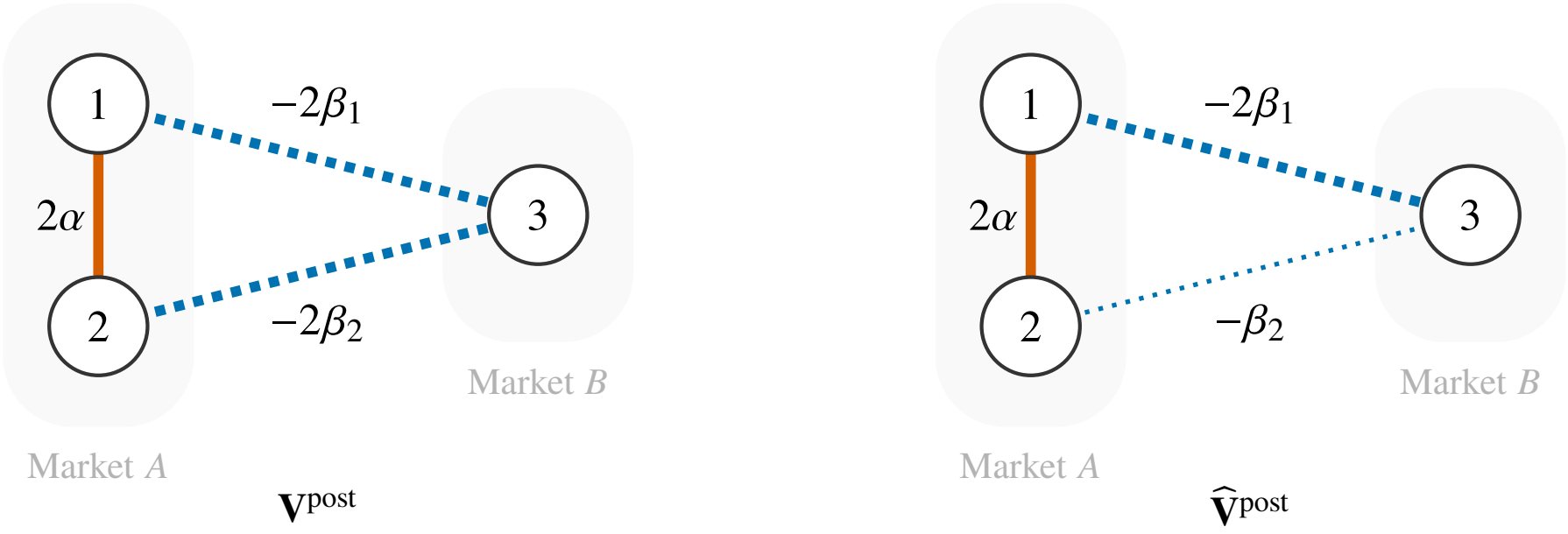
\begin{figure}[H]
\centering
\begin{tikzpicture}[scale=0.8,transform shape]
\definecolor{cbOrange}{RGB}{213,94,0}
\definecolor{cbBlue}{RGB}{0,114,178}
\tikzset{
prodnode/.style={circle,draw=black!80,thick,fill=white,minimum size=2.2em,inner sep=0pt,font=\bfseries},
marketbox/.style={fill=gray!5,rounded corners=15pt},
marketlabel/.style={font=\footnotesize,color=gray!60,anchor=north},
linklabel/.style={text=black,inner sep=1pt}
}
\begin{scope}[xshift=0cm]
\fill[marketbox] (-3.25,-2.0) rectangle (-1.45,2.0);
\fill[marketbox] (0.90,-1.20) rectangle (2.70,1.20);
\node[marketlabel] at (-2.35,-2.10) {Market $A$};
\node[marketlabel] at (1.80,-1.30) {Market $B$};
\coordinate (oneL) at (-2.35,1.05);
\coordinate (twoL) at (-2.35,-1.05);
\coordinate (threeL) at (1.80,0);
\draw[draw=cbOrange,line width=2.2pt] (oneL) -- (twoL);
\draw[draw=cbBlue,dotted,line width=2.2pt] (oneL) -- (threeL);
\draw[draw=cbBlue,dotted,line width=2.2pt] (twoL) -- (threeL);
\node[linklabel,left=2pt] at (-2.35,0) {$2\alpha$};
\node[linklabel,anchor=south] at (-0.28,0.80) {$-2\beta_1$};
\node[linklabel,anchor=north] at (-0.28,-0.80) {$-2\beta_2$};
\node[prodnode] at (oneL) {$1$};
\node[prodnode] at (twoL) {$2$};
\node[prodnode] at (threeL) {$3$};
\node[font=\small] at (-0.28,-2.75) {$\mathbf V^{\mathrm{post}}$};
\end{scope}
\begin{scope}[xshift=8.8cm]
\fill[marketbox] (-3.25,-2.0) rectangle (-1.45,2.0);
\fill[marketbox] (0.90,-1.20) rectangle (2.70,1.20);
\node[marketlabel] at (-2.35,-2.10) {Market $A$};
\node[marketlabel] at (1.80,-1.30) {Market $B$};
\coordinate (oneR) at (-2.35,1.05);
\coordinate (twoR) at (-2.35,-1.05);
\coordinate (threeR) at (1.80,0);
\draw[draw=cbOrange,line width=2.2pt] (oneR) -- (twoR);
\draw[draw=cbBlue,dotted,line width=2.2pt] (oneR) -- (threeR);
\draw[draw=cbBlue,dotted,line width=1.0pt] (twoR) -- (threeR);
\node[linklabel,left=2pt] at (-2.35,0) {$2\alpha$};
\node[linklabel,anchor=south] at (-0.28,0.80) {$-2\beta_1$};
\node[linklabel,anchor=north] at (-0.28,-0.80) {$-\beta_2$};
\node[prodnode] at (oneR) {$1$};
\node[prodnode] at (twoR) {$2$};
\node[prodnode] at (threeR) {$3$};
\node[font=\small] at (-0.28,-2.75) {$\widehat{\mathbf V}^{\mathrm{post}}$};
\end{scope}
\end{tikzpicture}
\caption{The correctly specified (left) and simplified (right) post-merger virtual networks.}
\label{fig:three_product_balanced_bias}
\end{figure}

An analyst simplifies this portfolio merger by considering only the newly internalized Pepsi--Dr Pepper substitution. This omits the newly internalized Dr Pepper--Frito-Lay complementarity while retaining the pre-existing Pepsi--Frito-Lay internalization. The simplified post-merger virtual network is
\[
\widehat{\mathbf V}^{\mathrm{post}}
\equiv
\mathbf V^{\mathrm{pre}}
+\alpha\mathbf M_{12}.
\]
Figure~\ref{fig:three_product_balanced_bias} shows the two post-merger virtual networks.

Restoring the omitted internalization amounts to the link-weight update $\mathbf V^{\mathrm{post}}-\widehat{\mathbf V}^{\mathrm{post}}=-\beta_2\mathbf M_{23}$, corresponding to internalizing the complementarity between Dr Pepper and Frito-Lay.
Applying Proposition~\ref{prop:merger_reduced} to this update yields the following cutoff.

\begin{cor}
\label{cor:average-soda-price-bias}
There exist weights $\kappa_1,\kappa_2>0$, depending only on $\alpha,\beta_1,\beta_2$, such that
\begin{equation}
\label{eq:average-soda-price-bias}
\widehat\mu_A^{\mathrm{post}}-\mu_A^{\mathrm{post}}
\gtrless 0
\quad\Longleftrightarrow\quad
\mu_3^{\mathrm{pre}}
\gtrless
\kappa_1\mu_1^{\mathrm{pre}}
+\kappa_2\mu_2^{\mathrm{pre}},
\end{equation}
where $\widehat\mu_A^{\mathrm{post}}$ and $\mu_A^{\mathrm{post}}$ denote aggregate soda markups under the simplified and correct networks, respectively.
The bias strictly increases with $\theta_B$ and $c_A$ and strictly decreases with $\theta_A$ and $c_B$.
\end{cor}

A higher pre-merger Frito-Lay markup strengthens the omitted incentive to lower Dr Pepper's price, contributing to overprediction.
Higher pre-merger soda markups instead raise Dr Pepper's predicted markup and lower Frito-Lay's, strengthening the omitted incentive to lower the chip price and stimulate soda demand.
Both effects shift the bias toward underprediction.
A higher chip demand intercept or soda marginal cost shifts the bias toward overprediction; a higher soda demand intercept or chip marginal cost shifts it toward underprediction.

\subsection{A Limitation of HHI-Based Merger Rankings}
The HHI increment reflects the market shares of the merging firms but does not account for the propagation of price changes across markets.
An HHI-based ranking of candidate mergers may therefore differ from one based on consumer-surplus effects.

Consider a balanced demand network with market partition $\{A,B\}$.
In market $A$, let $Q_A\equiv\sum_{i\in A}q_i$ denote total quantity and $h_{f,A}\equiv\sum_{i\in O_f\cap A}q_i/Q_A$ denote firm $f$'s quantity share.
The HHI in $A$ is $\mathrm{HHI}_A\equiv\sum_{f\in M}h_{f,A}^2$.
For an elementary merger involving products $1,2\in A$, the HHI increment evaluated at pre-merger quantities is
\begin{equation}
\Delta\mathrm{HHI}_A
=
\frac{2q_1^{\mathrm{pre}}q_2^{\mathrm{pre}}}{(Q_A^{\mathrm{pre}})^2}.
\label{eq:delta-hhi-elementary}
\end{equation}

To relate the HHI increment to first-order consumer-surplus effects, define the quantity-weighted markup multiplier for product $i$ by
\[
L_i^{\mathrm{pre}}
\equiv
\left[\mathbf L(\mathbf V^{\mathrm{pre}})\mathbf q^{\mathrm{pre}}\right]_i
=
\sum_{j\in N}q_j^{\mathrm{pre}}\ell_{ji}(\mathbf V^{\mathrm{pre}}).
\]
The negative of this multiplier measures the marginal consumer-surplus effect of a local pricing shock at product $i$, accounting for price responses in both markets.

\begin{prop}
\label{prop:HHI_summary}
Consider an elementary merger between products $1,2\in A$ without cost changes.
As $g_{12}\rightarrow0$, holding all other primitives fixed and assuming that $Q_A^{\mathrm{pre}}$ is bounded away from zero,
\begin{equation}
\frac{\Delta\mathrm{CS}}{(Q_A^{\mathrm{pre}})^2}
=
-g_{12}\Delta\mathrm{HHI}_A
\left(
\frac{L_1^{\mathrm{pre}}}{q_1^{\mathrm{pre}}}
+
\frac{L_2^{\mathrm{pre}}}{q_2^{\mathrm{pre}}}
\right)
+O(g_{12}^2).
\label{eq:hhi-consumer-surplus}
\end{equation}
\end{prop}

Among candidate mergers in the same market with the same substitution strength, HHI correctly ranks first-order consumer-surplus losses if the term in parentheses in \eqref{eq:hhi-consumer-surplus} is positive and constant across candidates.
The following example shows how differences in the quantity-weighted multiplier can reverse this ranking.

\begin{ex}[Reversal of concentration rankings]
\label{ex:hhi-complementary-market-size}
Consider markets $A=\{1,2,3,4\}$ and $B=\{5,6\}$, with all products initially separately owned.
I compare two candidate mergers, $(1,2)$ and $(3,4)$.
Set $g_{12}=g_{34}=0.2$ and $g_{15}=g_{25}=g_{36}=g_{46}=-0.18$.
All other within-market links have weight $0.01$, and all other cross-market links have weight $-0.01$.

Let the pre-merger quantity vector be $\mathbf q^{\mathrm{pre}}=(0.6,0.6,0.55,0.55,1,0.15)^\top$.\footnote{Set $c_i=3$ for all products and $\boldsymbol\theta=(2.711,2.711,2.34,2.34,5.061,3.31)^\top$. These parameters support the specified quantities and yield strictly positive prices and quantities before and after either merger.}
As Figure~\ref{fig:hhi-candidate-mergers} shows, the two merging pairs occupy symmetric positions in the demand network but differ in quantities.
Products $1$ and $2$ sell slightly more than products $3$ and $4$.
Product $5$, the close complement of products $1$ and $2$, sells considerably more than product $6$, the close complement of products $3$ and $4$.

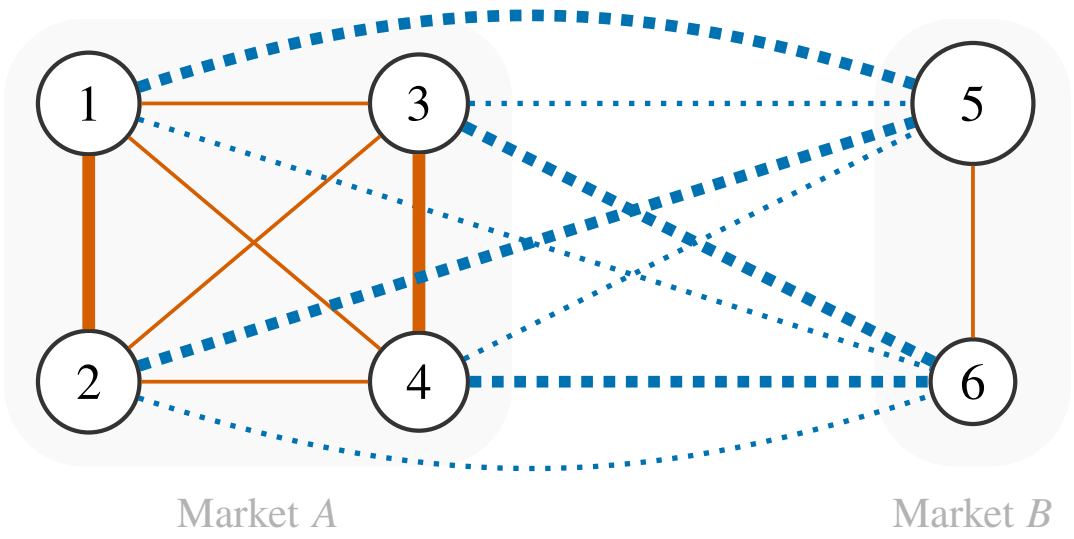
\begin{figure}[H]
\centering
\begin{tikzpicture}[scale=0.8,transform shape,baseline=(current bounding box.center)]
\definecolor{cbOrange}{RGB}{213,94,0}
\definecolor{cbBlue}{RGB}{0,114,178}
\tikzset{prodnode/.style={circle,draw=black!80,thick,fill=white,inner sep=0pt,font=\bfseries},marketlabel/.style={font=\footnotesize,color=gray!60,anchor=north},weaksub/.style={draw=cbOrange,line width=0.7pt},strongsub/.style={draw=cbOrange,line width=2.4pt},weakcomp/.style={draw=cbBlue,dotted,line width=1.0pt},strongcomp/.style={draw=cbBlue,dotted,line width=2.2pt}}
\fill[gray!5,rounded corners=15pt] (-4.20,-1.85) rectangle (0.00,1.85);
\fill[gray!5,rounded corners=15pt] (3.00,-1.85) rectangle (4.62,1.85);
\node[marketlabel] at (-2.10,-1.97) {Market $A$};
\node[marketlabel] at (3.81,-1.97) {Market $B$};
\node[prodnode,minimum size=0.84cm] (p1) at (-3.50,1.15) {$1$};
\node[prodnode,minimum size=0.84cm] (p2) at (-3.50,-1.15) {$2$};
\node[prodnode,minimum size=0.81cm] (p3) at (-0.77,1.15) {$3$};
\node[prodnode,minimum size=0.81cm] (p4) at (-0.77,-1.15) {$4$};
\node[prodnode,minimum size=1.00cm] (p5) at (3.81,1.15) {$5$};
\node[prodnode,minimum size=0.70cm] (p6) at (3.81,-1.15) {$6$};
\draw[weaksub] (p1) -- (p3);
\draw[weaksub] (p1) -- (p4);
\draw[weaksub] (p2) -- (p3);
\draw[weaksub] (p2) -- (p4);
\draw[weaksub] (p5) -- (p6);
\draw[weakcomp] (p1) -- (p6);
\draw[weakcomp] (p2) to[bend right=18] (p6);
\draw[weakcomp] (p3) -- (p5);
\draw[weakcomp] (p4) -- (p5);
\draw[strongsub] (p1) -- (p2);
\draw[strongsub] (p3) -- (p4);
\draw[strongcomp] (p1) to[bend left=18] (p5);
\draw[strongcomp] (p2) -- (p5);
\draw[strongcomp] (p3) -- (p6);
\draw[strongcomp] (p4) -- (p6);
\end{tikzpicture}
\caption{A balanced demand network with candidate mergers $\{1,2\}$ and $\{3,4\}$. Larger nodes indicate higher pre-merger quantities.}
\label{fig:hhi-candidate-mergers}
\end{figure}

Table~\ref{tab:hhi-complementary-market-size} compares the HHI increments with the first-order and exact consumer-surplus effects of the two mergers.

\begin{table}[H]
\centering
\caption{Concentration and consumer-surplus rankings. $\Delta\mathrm{CS}^{(1)}$ denotes the first-order approximation to $\Delta\mathrm{CS}$ from \eqref{eq:hhi-consumer-surplus}.}
\label{tab:hhi-complementary-market-size}
\small
\setlength{\tabcolsep}{10pt}
\renewcommand{\arraystretch}{1.1}
\begin{tabular}{@{}cccc@{}}
\toprule
Merger & $\Delta\mathrm{HHI}_A$ & $\Delta\mathrm{CS}^{(1)}$ & $\Delta\mathrm{CS}$\\
\midrule
$(1,2)$ & $0.136$ & $-0.286$ & $-0.353$\\
$(3,4)$ & $0.114$ & $-0.316$ & $-0.400$\\
\bottomrule
\end{tabular}
\end{table}

Both the first-order and exact consumer-surplus effects reverse the HHI-based ranking.
Despite its smaller HHI increment, merger $(3,4)$ causes a $13.5\%$ larger exact consumer-surplus loss.
Merger $(1,2)$ causes greater consumer losses in $A$ but also greater gains in $B$, largely because product $5$ sells considerably more than product $6$.
The difference in gains outweighs the difference in losses.
\hfill $\lozenge$
\end{ex}

\subsection{Market Size and the Informativeness of Demand Links}
\label{subsec:incomplete-demand-information}
Which demand links are most informative about the consumer-surplus effect of a merger when the network is only partially observed?
In a simple setting, I show how the answer depends on the size of the complementary market.

Consider a balanced network with markets $A=\{1,2\}$ and $B=\{3,4\}$, where all products are initially owned by separate firms.
Products $1$ and $2$ merge without cost changes.
Fix $q_1^{\mathrm{pre}}=q_2^{\mathrm{pre}}=1$ and suppose $q_3^{\mathrm{pre}}>q_4^{\mathrm{pre}}>0$.
I vary the size of the complementary market, $Q_B^{\mathrm{pre}}=q_3^{\mathrm{pre}}+q_4^{\mathrm{pre}}$, holding the quantity ratio $q_3^{\mathrm{pre}}/q_4^{\mathrm{pre}}$ fixed.

The analyst knows only that the cross-market links satisfy $g_{1i}=g_{2i}=-\beta_i$ for each $i\in B$, where $\beta_i\in\{\beta_-,\beta_0,\beta_+\}$ and $0<\beta_-<\beta_0<\beta_+$.
I restrict attention to market sizes for which all nine candidate networks admit both pre- and post-merger equilibria.
Observing either $\beta_3$ or $\beta_4$ reduces the set of candidate networks from nine to three.

Suppose the actual network has $\beta_3=\beta_4=\beta_0$.
Although either observation reveals the same strength of complementarity, the sets of possible consumer-surplus effects may differ.
Let $\Delta\mathrm{CS}(\beta_3,\beta_4)$ denote the consumer-surplus effect under coefficients $\beta_3$ and $\beta_4$, and let $\mathcal I_i$ denote the set of possible effects after observing $\beta_i=\beta_0$.
The following proposition ranks the lower and upper bounds of these sets as a function of the size of the complementary market.

\begin{prop}
\label{prop:market-size-information}
There exist cutoffs $0<Q_-\leq Q_+$ such that
\[
\begin{aligned}
\min\mathcal I_3<\min\mathcal I_4
<\Delta\mathrm{CS}(\beta_3,\beta_4)
<\max\mathcal I_4<\max\mathcal I_3
&\quad\text{if } Q_B^{\mathrm{pre}}<Q_-,\\
\min\mathcal I_4<\min\mathcal I_3
<\Delta\mathrm{CS}(\beta_3,\beta_4)
<\max\mathcal I_3<\max\mathcal I_4
&\quad\text{if } Q_B^{\mathrm{pre}}>Q_+.
\end{aligned}
\]
\end{prop}

Stronger complementarities amplify both consumer losses in the merging market and gains in the complementary market.
When the complementary market is sufficiently small, the additional losses dominate but are offset by greater gains associated with the larger firm.
Observing the smaller firm's complementarities thus yields tighter bounds on the consumer-surplus effect.
When the complementary market is sufficiently large, the additional gains dominate, reversing the ranking.
The following numerical example illustrates the magnitude of this reversal.

\begin{ex}[Market size and the informativeness of demand links]
Set $g_{12}=g_{34}=0.1$, $(\beta_-,\beta_0,\beta_+)=(0.05,0.1,0.15)$, and $q_3^{\mathrm{pre}}/q_4^{\mathrm{pre}}=3$.
I compare two market sizes, $Q_B^{\mathrm{pre}}=0.5$ and $Q_B^{\mathrm{pre}}=4.5$, which lie below $Q_-\approx0.582$ and above $Q_+\approx1.893$, respectively.
All nine candidate networks satisfy the maintained assumptions at both market sizes.

\begin{table}[H]
\centering
\caption{Bounds on consumer-surplus effects conditional on observing $\beta_i=0.1$.}
\label{tab:value-demand-links}
\small
\begin{tabular}{@{}cccc@{}}
\toprule
$Q_B^{\mathrm{pre}}$ & Observed coefficient & Bounds & Width\\
\midrule
$0.5$ & $\beta_3$ & $[-0.492,-0.469]$ & $0.023$\\
      & $\beta_4$ & $[-0.486,-0.475]$ & $0.011$\\
\midrule
$4.5$ & $\beta_3$ & $[-0.273,-0.212]$ & $0.061$\\
      & $\beta_4$ & $[-0.326,-0.156]$ & $0.170$\\
\bottomrule
\end{tabular}
\end{table}

As Table~\ref{tab:value-demand-links} shows, observing the smaller firm's coefficient rather than the larger firm's roughly halves the interval width in the small market.
In the large market, observing the larger firm's coefficient instead reduces the width by nearly two-thirds.
\hfill $\lozenge$
\end{ex}

\section{Extensions}
This section presents several extensions of the main analysis, including more general ownership changes, merger-induced cost shocks, and generalized linear demand.
Detailed derivations are provided in the Online Appendix.

\subsection{Simplifying General Ownership Changes}\label{sec:portfolio-mergers}
A general ownership change, such as a cross-market merger or partial divestiture, may add or remove internalized demand links of either sign.
When the resulting link-weight changes follow a small number of independent patterns, the local pricing shock can be summarized by aggregating products into \emph{effective product bundles}.

For illustration, consider a partial divestiture in which a firm with portfolio $\{1,2,3\}$ transfers product $3$ to a single-product firm owning product $4$.
Suppose the demand network is balanced with market partition $\{\{1,3\},\{2,4\}\}$.
The divestiture ends common ownership of substitutes $1$ and $3$ and of complements $2$ and $3$, and brings complements $3$ and $4$ under common ownership.
The post-divestiture portfolios are $\{1,2\}$ and $\{3,4\}$. 

Holding marginal costs fixed, this ownership change generates the local pricing shock evaluated at post-divestiture markups:
\begin{equation}
\label{eq:portfolio-local-shocks}
\Delta\mathbf V\boldsymbol\mu^{\mathrm{post}}
=
-\mu_3^{\mathrm{post}}
\left(
g_{13}\mathbf e_1+g_{23}\mathbf e_2
\right)
-
\left(
g_{13}\mu_1^{\mathrm{post}}
+
g_{23}\mu_2^{\mathrm{post}}
\right)\mathbf e_3
+
g_{34}
\left(
\mu_4^{\mathrm{post}}\mathbf e_3
+
\mu_3^{\mathrm{post}}\mathbf e_4
\right).
\end{equation}
The first two terms capture the removal of internalization between product $3$ and products $1$ and $2$, and the last captures the newly internalized interaction between products $3$ and $4$.

The divestiture changes demand internalization only through product $3$.
These changes can be summarized by an effective product bundle of products $1$, $2$, and $4$, defined by
\[
\mathbf b
\equiv
-g_{13}\mathbf e_1-g_{23}\mathbf e_2+g_{34}\mathbf e_4.
\]
The weights reflect the removal of internalization with products $1$ and $2$ and its introduction with product $4$.
For $h\in\{\mathrm{pre},\mathrm{post}\}$, define the effective bundle markup by $\mu_{\mathbf b}^h\equiv\mathbf b^\top\boldsymbol\mu^h$.
Equation~\eqref{eq:portfolio-local-shocks} simplifies to
\begin{equation}
\label{eq:portfolio-bundle-shocks}
\Delta\mathbf V\boldsymbol\mu^{\mathrm{post}}
=
\mu_3^{\mathrm{post}}\mathbf b
+
\mu_{\mathbf b}^{\mathrm{post}}\mathbf e_3.
\end{equation}
The local pricing shock now depends on only two post-divestiture markup statistics.

As in an elementary merger, the analysis reduces to two linear equations in two unknowns.
Define the pre-divestiture markup multipliers for the effective bundle by $\ell_{3\mathbf b}^{\mathrm{pre}}\equiv\mathbf e_3^\top\mathbf L(\mathbf V^{\mathrm{pre}})\mathbf b$ and $\ell_{\mathbf b\mathbf b}^{\mathrm{pre}}\equiv\mathbf b^\top\mathbf L(\mathbf V^{\mathrm{pre}})\mathbf b$.
Proposition~\ref{prop:merger_reduced} yields
\[
\begin{pmatrix}
\Delta\mu_3\\
\Delta\mu_{\mathbf b}
\end{pmatrix}
=
\begin{pmatrix}
\ell_{3\mathbf b}^{\mathrm{pre}} &
\ell_{33}^{\mathrm{pre}}\\
\ell_{\mathbf b\mathbf b}^{\mathrm{pre}} &
\ell_{3\mathbf b}^{\mathrm{pre}}
\end{pmatrix}
\begin{pmatrix}
\mu_3^{\mathrm{post}}\\
\mu_{\mathbf b}^{\mathrm{post}}
\end{pmatrix},
\]
where $\Delta\mu_{\mathbf b}\equiv\mu_{\mathbf b}^{\mathrm{post}}-\mu_{\mathbf b}^{\mathrm{pre}}$.
Solving this system shows that product $3$'s markup increases if and only if
\begin{equation}
\label{eq:divestiture-markup-sign}
|g_{23}|\mu_2^{\mathrm{pre}}
+
\frac{
\ell_{3\mathbf b}^{\mathrm{pre}}
+
\ell_{33}^{\mathrm{pre}}\ell_{\mathbf b\mathbf b}^{\mathrm{pre}}
-(\ell_{3\mathbf b}^{\mathrm{pre}})^2
}
{\ell_{33}^{\mathrm{pre}}}
\mu_3^{\mathrm{pre}}
>
g_{13}\mu_1^{\mathrm{pre}}
+
|g_{34}|\mu_4^{\mathrm{pre}}.
\end{equation}

The condition is easier to satisfy when complementary product $2$ has a higher pre-divestiture markup and substitute product $1$ and complementary product $4$ have lower pre-divestiture markups.
A partial divestiture intended to strengthen competition between products $1$ and $3$ may therefore have the unintended effect of raising product $3$'s markup.

\subsection{Merger-Induced Cost Shocks}
\label{section:foreclosure_effects}
I now examine how merger-induced cost changes interact with the effects of ownership changes.
The preceding analysis of cross-market propagation and quantity alignment explains why merger-induced cost reductions need not make a merger more favorable to consumers.

Let $\Delta\mathbf c\equiv\mathbf c^{\mathrm{post}}-\mathbf c^{\mathrm{pre}}$ denote the vector of marginal cost changes.
Proposition~\ref{prop:merger_reduced} gives the corresponding price changes as
\begin{equation}
\label{eq:merger-cost-price-effects}
\Delta\mathbf p
=
\frac12\Delta\mathbf c
+
\mathbf L(\mathbf V^{\mathrm{pre}})
\left[
\Delta\mathbf V\boldsymbol\mu^{\mathrm{post}}
+
\frac12(2\mathbf G-\mathbf V^{\mathrm{pre}})\Delta\mathbf c
\right].
\end{equation}
A cost change at a product contributes half the cost change directly to its price and generates additional pricing pressures at products outside its owner's pre-merger portfolio.
Both ownership- and cost-induced pricing pressures propagate through the same pre-merger virtual demand network.

A cost-induced price reduction shifts demand away from substitutes and toward complements, creating downward and upward pricing pressures on other firms' products.
In a balanced network, propagation reinforces both effects.
As in the analysis of quantity alignment, consumer losses in the complementary market can outweigh gains in the product's own market if price increases occur at products with large quantities.
The following example shows that cost reductions can turn a merger that benefits consumers into one that harms them.

\begin{ex}[Cost reductions and consumer surplus]
Return to the three-product balanced network in Example~\ref{ex:two-by-two-opposite-sign}, but let products $1$ and $2$ merge.
Set $g_{12}=0.1$, $g_{13}=g_{23}=-0.2$, $\boldsymbol\theta=(5,5,13.9)^\top$, and $\mathbf c^{\mathrm{pre}}=\mathbf 1$.
Table~\ref{tab:cost-reduction-cs} compares the merger with and without reductions in both insiders' marginal costs from $1$ to $0.2$.\footnote{All equilibrium prices and quantities are strictly positive in both cases.}

\begin{table}[H]
\centering
\caption{Merger effects with and without cost reductions.}
\label{tab:cost-reduction-cs}
\small
\begin{tabular}{@{}lcc@{}}
\toprule
& Without cost reductions & With cost reductions\\
\midrule
$\Delta p_1=\Delta p_2$ & $0.305$ & $-0.140$\\
$\Delta p_3$ & $-0.122$ & $0.056$\\
$\Delta\mathrm{CS}$ & $0.096$ & $-0.027$\\
\bottomrule
\end{tabular}
\end{table}

Without cost reductions, the merger benefits consumers despite raising both insiders' prices.
With cost reductions, it harms consumers despite lowering both insiders' prices, because consumer losses in the complementary market outweigh gains in the merging market.
\hfill $\lozenge$
\end{ex}

\subsection{Financial Interests and Pricing Control}
\label{sec:cross-ownership}
A full merger internalizes demand interactions between the merging firms' products in both directions.
Partial acquisitions can instead separate profit claims from pricing control \citep{OBrienSalop2000,BritoRibeiroVasconcelos2014}.
I allow for directed links in the virtual demand network and show why the direction of profit internalization is particularly important when firms sell complementary products.

Consider products $i\in A$ and $j\in B$ in a balanced demand network with market partition $\{A,B\}$, where all products are initially owned by separate firms.
I  compare two transactions by the owner of product $i$: acquiring a financial interest in product $j$ without pricing influence, and acquiring pricing influence over product $j$ without a financial interest.

First, suppose the owner of product $i$ acquires a share $\phi_{ij}\in(0,1)$ of product $j$'s profits without acquiring influence over $p_j$.
The owner of product $i$ now maximizes $\Pi_i(\mathbf p)+\phi_{ij}\Pi_j(\mathbf p)$ with respect to $p_i$, whereas the owner of product $j$ continues to maximize $\Pi_j(\mathbf p)$.
This changes only the weight $v_{ij}$ on the directed link $j\to i$, from $g_{ij}$ to $(1+\phi_{ij})g_{ij}$.
Using the identity in Proposition~\ref{prop:merger_reduced} and the rank-one form $\Delta\mathbf V=\phi_{ij}g_{ij}\mathbf e_i\mathbf e_j^\top$ yields
\begin{equation}
\label{eq:one_sided_cross_ownership_effect}
\Delta\boldsymbol\mu
=
\phi_{ij}g_{ij}\mu_j^{\mathrm{post}}
\mathbf L(\mathbf V^{\mathrm{pre}})\mathbf e_i
=
\frac{\phi_{ij}g_{ij}\mu_j^{\mathrm{pre}}}
{1-\phi_{ij}g_{ij}\ell_{ji}(\mathbf V^{\mathrm{pre}})}
\mathbf L(\mathbf V^{\mathrm{pre}})\mathbf e_i.
\end{equation}
Acquiring a financial interest in a complementary product creates downward pricing pressure on the acquiring firm's own product $i\in A$.

Alternatively, suppose the owner of product $i$ acquires influence over $p_j$ without acquiring a share of product $j$'s profits.
Let $p_j$ be chosen to maximize $\Pi_j(\mathbf p)+\chi_{ji}\Pi_i(\mathbf p)$, where $\chi_{ji}>0$ captures the degree of pricing influence, with product $i$'s pricing objective unchanged.
This changes only the weight $v_{ji}$ on the reverse link $i\to j$, from $g_{ij}$ to $(1+\chi_{ji})g_{ij}$.
The same argument, now with $\Delta\mathbf V=\chi_{ji}g_{ij}\mathbf e_j\mathbf e_i^\top$, yields
\begin{equation}
\label{eq:pricing_influence_effect}
\Delta\boldsymbol\mu
=
\chi_{ji}g_{ij}\mu_i^{\mathrm{post}}
\mathbf L(\mathbf V^{\mathrm{pre}})\mathbf e_j
=
\frac{\chi_{ji}g_{ij}\mu_i^{\mathrm{pre}}}
{1-\chi_{ji}g_{ij}\ell_{ij}(\mathbf V^{\mathrm{pre}})}
\mathbf L(\mathbf V^{\mathrm{pre}})\mathbf e_j.
\end{equation}
The downward pricing pressure now arises at product $j\in B$ rather than at product $i\in A$.

For acquisitions of complements, unlike those of substitutes, the distinction between financial interests and pricing control matters not only for the magnitude but also for the direction of price changes.
Acquiring a financial interest benefits consumers if price reductions in the acquiring firm's market outweigh price increases in the target firm's market in quantity-weighted terms.
For acquisitions of pricing control, the roles of the two markets are reversed.

\subsection{Cournot Competition}
The network approach also applies to Cournot competition.
Under the same consumer preferences, a balanced demand network yields an antibalanced inverse-demand network.
More importantly, balance of the original demand network makes the signs of merger-induced price changes across markets robust to whether firms compete in prices or quantities.

Under Cournot competition, each firm $f$ chooses quantities $(q_i)_{i\in O_f}$.
The demand system in the Bertrand model implies inverse demand $\mathbf p=\mathbf H(\boldsymbol\theta-\mathbf q)$, where $\mathbf H\equiv2(\mathbf I-2\mathbf G)^{-1}$.
To normalize the own-quantity coefficients to $-1/2$, multiply each quantity $q_i$ by $\sqrt{2H_{ii}}$ and divide the corresponding price and marginal cost by the same factor.
Using the same notation for the rescaled variables, inverse demand net of marginal cost is
\begin{equation}
p_i(\mathbf q)-c_i
=
s_i^{\mathrm C}-\frac12 q_i
+\sum_{j\neq i}g_{ij}^{\mathrm C}q_j,
\label{eq:cournot_inverse_demand}
\end{equation}
where $s_i^{\mathrm C}$ is the inverse-demand intercept net of marginal cost.
The inverse-demand network $\mathbf G^{\mathrm C}\equiv[g_{ij}^{\mathrm C}]$ is symmetric with zero diagonal and off-diagonal entries $g_{ij}^{\mathrm C}=-H_{ij}/(2\sqrt{H_{ii}H_{jj}})$.
Negative links represent substitution in inverse demand, and positive links represent complementarity.
In general, these signs need not be opposite to those of the corresponding links in $\mathbf G$.

As in the Bertrand model, define the virtual inverse-demand network $\mathbf V^{\mathrm C}$ by doubling the weights of links in $\mathbf G^{\mathrm C}$ between products owned by the same firm.
With $\mathbf s^{\mathrm C}\equiv(s_i^{\mathrm C})_{i\in N}$, the firms' first-order conditions yield
\begin{equation}
(\mathbf I-\mathbf V^{\mathrm C})\mathbf q
=
\mathbf s^{\mathrm C}.
\label{eq:cournot_network_system}
\end{equation}
Since this system has the same form as the Bertrand markup system, the shock-propagation representation applies directly to merger-induced quantity changes.

Now suppose the original demand network $\mathbf G$ is balanced.
The off-diagonal entries of $\mathbf H$ are positive within markets and negative across markets, so both $\mathbf G^{\mathrm C}$ and $\mathbf V^{\mathrm C}$ are antibalanced with the same partition.
The price-sign result under Bertrand competition also holds under Cournot competition: with marginal costs unchanged, a merger between firms whose portfolios are contained in the same market raises every price in that market and lowers every price in the complementary market.
This robustness to the choice of strategic variable relies on balance of the original demand network, not merely on antibalance of the inverse-demand network.

\subsection{Generalized Linear Demand}
The network approach extends to nonlinear own-price effects.
In the generalized linear demand system studied by \citet{NockeSchutz2026}, demand for product $i$ is
\[
q_i(\mathbf p)
=
\theta_i-h_i(p_i)+\sum_{j\neq i}g_{ij}p_j,
\]
where each $h_i$ is twice continuously differentiable and strictly increasing.
The baseline model corresponds to $h_i(p_i)=p_i/2$.
I continue to assume constant marginal costs and a symmetric demand network $\mathbf G$ with zero diagonal, and define the virtual demand network as before.

To collect the own-markup terms in the pricing conditions, define $\psi_i(\mu_i)\equiv h_i(c_i+\mu_i)+\mu_i h_i'(c_i+\mu_i)$ and $\boldsymbol\psi(\boldsymbol\mu)\equiv(\psi_i(\mu_i))_{i\in N}$.
The first-order conditions become
\begin{equation}
\label{eq:nonlinear_markup_system}
\boldsymbol\psi(\boldsymbol\mu)-\mathbf V\boldsymbol\mu
=
\boldsymbol\theta+\mathbf G\mathbf c.
\end{equation}
As in the baseline model, the ownership structure enters the markup system only through $\mathbf V$.

To separate local pricing shocks from their propagation, let $\boldsymbol\Phi(\mathbf x)$ denote the markup change induced by a pricing shock $\mathbf x$ under pre-merger ownership.
Under the regularity conditions in the Online Appendix, this response is uniquely characterized by
\begin{equation}
\label{eq:nonlinear_propagation_map}
\boldsymbol\psi(\boldsymbol\mu^{\mathrm{pre}}
+\boldsymbol\Phi(\mathbf x))
-\boldsymbol\psi(\boldsymbol\mu^{\mathrm{pre}})
-\mathbf V^{\mathrm{pre}}\boldsymbol\Phi(\mathbf x)
=
\mathbf x.
\end{equation}
Holding marginal costs fixed, subtracting the pre-merger markup system from the post-merger system yields the nonlinear counterpart of Proposition~\ref{prop:merger_reduced}:
\begin{equation}
\label{eq:nonlinear_merger_propagation}
\Delta\boldsymbol\mu
=
\boldsymbol\Phi(\Delta\mathbf V\boldsymbol\mu^{\mathrm{post}}).
\end{equation}
In the baseline model, $\boldsymbol\Phi(\mathbf x)=\mathbf L(\mathbf V^{\mathrm{pre}})\mathbf x$.
Own-price nonlinearity alters the propagation map but leaves the form of the local pricing shock unchanged.

The two-dimensional reduction for elementary mergers also extends to this case.
Consider two single-product firms selling products $1$ and $2$, each placing weight $t\in[0,1]$ on the other's profit.
The virtual demand network is $\mathbf V(t)=\mathbf V^{\mathrm{pre}}+tg_{12}\mathbf M_{12}$, where $t=0$ corresponds to independent profit maximization and $t=1$ reproduces the pricing incentives under common ownership.
Let $\boldsymbol\mu(t)$ denote the equilibrium markup vector and $\mathbf x(t)\equiv tg_{12}[\mu_2(t)\mathbf e_1+\mu_1(t)\mathbf e_2]$ the local pricing shock.
Given the propagation map, \eqref{eq:nonlinear_merger_propagation} reduces the feedback from profit internalization to a two-dimensional system in the insider markups:
\begin{equation}
\label{eq:nonlinear_insider_system}
\begin{pmatrix}
\mu_1(t)\\
\mu_2(t)
\end{pmatrix}
=
\begin{pmatrix}
\mu_1^{\mathrm{pre}}\\
\mu_2^{\mathrm{pre}}
\end{pmatrix}
+
\begin{pmatrix}
\Phi_1(\mathbf x(t))\\
\Phi_2(\mathbf x(t))
\end{pmatrix}.
\end{equation}

For local comparative statics, the relevant markup multiplier matrix is the Jacobian of $\boldsymbol\Phi$ at $\mathbf x=\mathbf 0$.
Let $\ell_{ij}(0)$ denote the $(i,j)$ entry of this matrix, $[\operatorname{diag}(\psi_m'(\mu_m^{\mathrm{pre}}))-\mathbf V^{\mathrm{pre}}]^{-1}$.
Differentiating \eqref{eq:nonlinear_insider_system} at $t=0$ yields
\begin{equation}
\label{eq:nonlinear_insider_comparative_statics}
\begin{pmatrix}
\mu_1'(0)\\
\mu_2'(0)
\end{pmatrix}
=
g_{12}
\begin{pmatrix}
\ell_{12}(0) & \ell_{11}(0)\\
\ell_{22}(0) & \ell_{12}(0)
\end{pmatrix}
\begin{pmatrix}
\mu_1^{\mathrm{pre}}\\
\mu_2^{\mathrm{pre}}
\end{pmatrix},
\end{equation}
where $\ell_{12}(0)=\ell_{21}(0)$ by symmetry.
The local comparative statics retain the structure of the baseline model, with the markup multipliers now incorporating own-price slopes and curvature.
In particular, the sign reversal in Corollary~\ref{cor:sign-insider-effects} has a local counterpart under generalized linear demand.

\section{Conclusion}
This paper studies merger effects in a multiproduct Bertrand model with linear demand that allows for both substitution and complementarity.
I express merger-induced markup changes as the propagation of local pricing shocks through a virtual demand network that adjusts link weights for common ownership.

In an elementary merger, internalizing substitution raises the average normalized markup and narrows the gap between insiders; internalizing complementarity has the opposite effects.
Sufficient asymmetry in pre-merger normalized markups can cause the insiders' markups to move in opposite directions.

The allocation of link strengths also shapes cross-market merger effects.
In balanced networks, joint sorting can amplify the aggregate markup increase in the merging market and the aggregate markup reduction in the complementary market even with local pricing pressures held fixed.
Whether this mitigates consumer harm depends on the alignment of price reductions with quantities.

This dependence on quantity alignment also matters when cross-market complementarity is unobserved.
Under portfolio symmetry and uniform admissibility, greater concentration of quantity profiles across firms in the complementary market, in the sense of multivariate majorization, widens the interval of consumer-surplus effects consistent with the observed information.

The linear demand specification, though restrictive, makes the pricing model tractable enough to embed in a richer model of firms' decisions.
A natural extension would allow firms to choose product design or interoperability before setting prices.
Such an extension could clarify when merger-induced changes in substitution and complementarity reinforce or offset the price effects of common ownership.

\appendix
\refstepcounter{section}
\section*{Appendix: Proofs}
\addcontentsline{toc}{section}{Appendix: Omitted Proofs}

\subsection{Proof of Proposition~\ref{proposition:eqm}}
\begin{proof}
The set of feasible price profiles is open and convex.
By strict concavity of each firm's joint profit in its own prices, a feasible price profile is a Nash equilibrium if and only if it satisfies all firms' first-order conditions, which are equivalent to $(\mathbf I-\mathbf V)\boldsymbol\mu=\mathbf s$.
Since $\mathbf I-\mathbf V$ is positive definite, this system has the unique solution $\boldsymbol\mu^*=\mathbf L(\mathbf V)\mathbf s$.
The corresponding price profile $\mathbf c+\mathbf L(\mathbf V)\mathbf s$ is feasible if and only if it is strictly positive componentwise and yields strictly positive quantities under \eqref{eq:demand}.
\end{proof}

\subsection{Proof of Proposition~\ref{prop:merger_reduced}}
\begin{proof}
By Proposition~\ref{proposition:eqm}, subtracting the pre-merger markup system from the post-merger system gives
\[
\begin{aligned}
\Delta\mathbf s
&=(\mathbf I-\mathbf V^{\mathrm{post}})\boldsymbol\mu^{\mathrm{post}}
 -(\mathbf I-\mathbf V^{\mathrm{pre}})\boldsymbol\mu^{\mathrm{pre}}\\
&=(\mathbf I-\mathbf V^{\mathrm{pre}})\Delta\boldsymbol\mu
 -\Delta\mathbf V\boldsymbol\mu^{\mathrm{post}}.
\end{aligned}
\]
Moving the ownership term to the left and multiplying by $\mathbf L(\mathbf V^{\mathrm{pre}})$ gives \eqref{eq:merger_propagation}.
Alternatively, collecting the terms in $\Delta\boldsymbol\mu$ at post-merger link weights gives
$(\mathbf I-\mathbf V^{\mathrm{post}})\Delta\boldsymbol\mu
=\Delta\mathbf s+\Delta\mathbf V\boldsymbol\mu^{\mathrm{pre}}$.
Multiplying by the post-merger multiplier matrix yields
\begin{equation}
\Delta\boldsymbol\mu
=\mathbf L(\mathbf V^{\mathrm{post}})
 \bigl(\Delta\mathbf V\boldsymbol\mu^{\mathrm{pre}}+\Delta\mathbf s\bigr).
\label{eq:app-post-merger-propagation}
\end{equation}
\end{proof}

\subsection{Proof of Lemma~\ref{lem:balanced-multipliers}}
\begin{proof}
Fix an ownership structure $\mathcal O$. Common ownership doubles the weight of a link and preserves its sign. Let $\mathbf D$ be diagonal with $d_i=1$ for $i\in A$ and $d_i=-1$ for $i\in B$. By balance, $\overline{\mathbf V}=\mathbf D\mathbf V\mathbf D$ has entries $|v_{ij}|$, strictly positive off the diagonal.

As established before Proposition~\ref{proposition:eqm}, $\mathbf I-\mathbf V$ is positive definite for every $\mathcal O$. Since $\mathbf D^2=\mathbf I$, the matrix $\mathbf I-\overline{\mathbf V}=\mathbf D(\mathbf I-\mathbf V)\mathbf D$ is also positive definite. Thus $\lambda_{\max}(\overline{\mathbf V})<1$. As $\overline{\mathbf V}$ is symmetric and nonnegative, its spectral radius $\rho(\overline{\mathbf V})$ equals this largest eigenvalue. The Neumann series gives
\[
\mathbf D\mathbf L(\mathbf V)\mathbf D
=(\mathbf I-\overline{\mathbf V})^{-1}
=\sum_{\nu=0}^{\infty}\overline{\mathbf V}^{\,\nu}
\geq \mathbf I+\overline{\mathbf V}>\mathbf 0
\]
entrywise. The $(i,j)$ entry on the left is $d_i d_j\ell_{ij}(\mathbf V)$. Since $d_i d_j=1$ within a market and $d_i d_j=-1$ across markets, the stated signs follow.
\end{proof}

\subsection{Proof of Proposition~\ref{prop:spectral_elementary_merger}}
\begin{proof}
Adding the two rows of \eqref{eq:normalized-insider-system} gives an equation for the sum of the insiders' normalized markups. Subtracting row $j$ from row $i$ gives the corresponding equation for their difference. With the upper sign for the sum and the lower sign for the difference, the two equations are
\[
\left[1-g_{12}\left(\ell_{12}^{\mathrm{pre}}\pm \sqrt{\ell_{11}^{\mathrm{pre}}\ell_{22}^{\mathrm{pre}}}\right)\right]
\bigl(\widetilde\mu_i^{\mathrm{post}}\pm\widetilde\mu_j^{\mathrm{post}}\bigr)
=
\widetilde\mu_i^{\mathrm{pre}}\pm\widetilde\mu_j^{\mathrm{pre}}.
\]

The goal is to establish $0<\lambda_-<1<\lambda_+$ for substitutes and $0<\lambda_+<1<\lambda_-$ for complements.
Let $d_+$ and $d_-$ denote the denominators of the sum and difference multipliers, respectively, so that
\[
d_\pm\equiv 1-g_{12}\left(\ell_{12}^{\mathrm{pre}}\pm
\sqrt{\ell_{11}^{\mathrm{pre}}\ell_{22}^{\mathrm{pre}}}\right),
\qquad
\lambda_\pm=\frac{1}{d_\pm}.
\]

Since $\mathbf L(\mathbf V^{\mathrm{pre}})=(\mathbf I-\mathbf V^{\mathrm{pre}})^{-1}$ is symmetric positive definite, its principal submatrix for products $1$ and $2$ has positive determinant. Thus
\[
\begin{vmatrix}
\ell_{11}^{\mathrm{pre}} & \ell_{12}^{\mathrm{pre}} \\
\ell_{12}^{\mathrm{pre}} & \ell_{22}^{\mathrm{pre}}
\end{vmatrix}
=\ell_{11}^{\mathrm{pre}}\ell_{22}^{\mathrm{pre}}-(\ell_{12}^{\mathrm{pre}})^2
>0.
\]
Taking square roots gives $|\ell_{12}^{\mathrm{pre}}|<\sqrt{\ell_{11}^{\mathrm{pre}}\ell_{22}^{\mathrm{pre}}}$. Hence $d_+<1<d_-$ for substitutes ($g_{12}>0$) and $d_-<1<d_+$ for complements ($g_{12}<0$).

It remains to show that $d_+>0$ for substitutes and $d_->0$ for complements. In each case the other denominator exceeds one, so it suffices to show that $d_+d_->0$. Factor the post-merger matrix as
\[
\mathbf I-\mathbf V^{\mathrm{post}}
=(\mathbf I-\mathbf V^{\mathrm{pre}})
 \bigl[\mathbf I-\mathbf L(\mathbf V^{\mathrm{pre}})\Delta\mathbf V\bigr].
\]
The merger adds $g_{12}$ to entries $(1,2)$ and $(2,1)$ of the virtual demand network, so $\Delta\mathbf V$ is zero elsewhere. Hence the first column of $\mathbf L(\mathbf V^{\mathrm{pre}})\Delta\mathbf V$ is $g_{12}$ times the second column of $\mathbf L(\mathbf V^{\mathrm{pre}})$, and its second column is $g_{12}$ times the first. All remaining columns are zero. With products $1$ and $2$ listed first, subtracting this product from the identity gives
\[
\mathbf I-\mathbf L(\mathbf V^{\mathrm{pre}})\Delta\mathbf V
=
\begin{pmatrix}
1-g_{12}\ell_{12}^{\mathrm{pre}} & -g_{12}\ell_{11}^{\mathrm{pre}} & \mathbf 0 \\
-g_{12}\ell_{22}^{\mathrm{pre}} & 1-g_{12}\ell_{12}^{\mathrm{pre}} & \mathbf 0 \\
-g_{12}(\ell_{k2}^{\mathrm{pre}})_{k=3}^{n} &
-g_{12}(\ell_{k1}^{\mathrm{pre}})_{k=3}^{n} & \mathbf I_{n-2}
\end{pmatrix},
\]
where $(\ell_{kj}^{\mathrm{pre}})_{k=3}^{n}$ is the column vector of entries in column $j$ for outsider products $k=3,\ldots,n$. The matrix $\mathbf I_{n-2}$ is the $(n-2)\times(n-2)$ identity matrix indexed by these outsiders, and each $\mathbf 0$ is a row of $n-2$ zeros. Since the matrix is block lower triangular and $\det(\mathbf I_{n-2})=1$, its determinant equals that of the $2\times2$ block for products $1$ and $2$. Taking determinants in the factorization above yields
\[
\begin{aligned}
\frac{\det(\mathbf I-\mathbf V^{\mathrm{post}})}
     {\det(\mathbf I-\mathbf V^{\mathrm{pre}})}
&=\det\!\bigl[\mathbf I-\mathbf L(\mathbf V^{\mathrm{pre}})\Delta\mathbf V\bigr] \\
&=(1-g_{12}\ell_{12}^{\mathrm{pre}})^2
  -g_{12}^2\ell_{11}^{\mathrm{pre}}\ell_{22}^{\mathrm{pre}}
=d_+d_-.
\end{aligned}
\]
Both $\mathbf I-\mathbf V^{\mathrm{post}}$ and $\mathbf I-\mathbf V^{\mathrm{pre}}$ are positive definite, so $d_+d_->0$.

For substitutes, $0<d_+<1<d_-$. For complements, $0<d_-<1<d_+$. Taking reciprocals gives $0<\lambda_-<1<\lambda_+$ and $0<\lambda_+<1<\lambda_-$, respectively. If $g_{12}=0$, then $d_+=d_-=1$ and both multipliers equal one.

The post-merger sum is therefore $\lambda_+$ times its pre-merger value, and the post-merger difference is $\lambda_-$ times its pre-merger value. Insider $i$'s normalized markup is half the sum of these two quantities. Subtracting its pre-merger value gives \eqref{eq:insider-decomposition}.
\end{proof}

\subsection{Proof of Corollary~\ref{cor:sign-insider-effects}}
\begin{proof}
Each insider is owned by a single-product firm before the merger, so \eqref{equationFOC} gives $\mu_i^{\mathrm{pre}}=2q_i^{\mathrm{pre}}>0$. Thus the sum of the two pre-merger normalized markups is positive, and their difference in the order $1,2$ is positive by assumption.

In \eqref{eq:insider-decomposition}, the common component has the sign of $g_{12}$ for both insiders. The relative component has the same sign for insider $2$, whose normalized markup is lower, and the opposite sign for insider $1$. Hence insider $2$'s change has the sign of $g_{12}$. Insider $1$'s change has the opposite sign exactly when its relative component exceeds its common component in magnitude, or equivalently when
\[
|\lambda_--1|\,
(\widetilde\mu_1^{\mathrm{pre}}-\widetilde\mu_2^{\mathrm{pre}})
>
|\lambda_+-1|\,
(\widetilde\mu_1^{\mathrm{pre}}+\widetilde\mu_2^{\mathrm{pre}}).
\]
The assumption $g_{12}\ne0$ implies $|\lambda_--1|>0$. Dividing by this factor and by the positive sum of normalized markups gives \eqref{eq:insider-reversal}. At equality, insider $1$'s markup is unchanged. The positive normalization preserves the sign of each insider's markup change.
\end{proof}

\subsection{Proof of Lemma~\ref{lem:joint-sorting-feedback}}
\begin{proof}[\textup{Proof}]
Fix $i\in A$ and $H\in\{A,B\}$. For each $r\notin\{j,k\}$, the links $r$--$j$ and $r$--$k$ receive the same ownership adjustment. If $j$ and $k$ share an owner, either both links are internalized or neither is. If each belongs to a single-product firm, neither link is internalized. Their magnitudes in $\mathbf V$ are thus their magnitudes in $\mathbf G$ multiplied by the same positive factor, either one or two. Sorting the two demand links sorts the corresponding virtual links in the same order, with strict sorting preserved.

\par\smallskip\noindent\textbf{Step 1. Write the difference in market multipliers.}\par\nobreak\noindent
Let $\mathbf D$ be diagonal with $d_r=1$ in $A$ and $d_r=-1$ in $B$, and set $\overline{\mathbf V}=\mathbf D\mathbf V\mathbf D$. By balance, its entries are $|v_{rs}|$. Lemma~\ref{lem:balanced-multipliers} gives the entrywise positivity of the transformed multiplier matrix
\[
\overline{\mathbf L}
=\mathbf D\mathbf L(\mathbf V)\mathbf D
=(\mathbf I-\overline{\mathbf V})^{-1}.
\]
A prime denotes the sorted network, for which $\overline{\mathbf L}'$ is also entrywise positive.

Let $\mathbf e_H=\sum_{r\in H}\mathbf e_r\in\mathbb R^n$ be the indicator vector of market $H$. The multipliers from $i$ have the same sign throughout $H$, giving $|\ell_i^H(\mathbf V)|=\mathbf e_H^\top\overline{\mathbf L}\mathbf e_i$. Write $\mathbf x=\overline{\mathbf L}\mathbf e_i$ and $\mathbf y=\overline{\mathbf L}'\mathbf e_H$. Thus $x_r$ measures the magnitude of the markup change at $r$ from a unit increase in the direct markup shifter at $i$. By symmetry, $y_r$ is the magnitude of the aggregate markup response in $H$ to a unit increase at $r$ in the sorted network. The identity $\overline{\mathbf L}'-\overline{\mathbf L}=\overline{\mathbf L}'(\overline{\mathbf V}'-\overline{\mathbf V})\overline{\mathbf L}$ gives
\begin{equation}
|\ell_i^H(\mathbf V')|-|\ell_i^H(\mathbf V)|
=\mathbf y^\top(\overline{\mathbf V}'-\overline{\mathbf V})\mathbf x.
\label{eq:app-js-kernel}
\end{equation}

\par\smallskip\noindent\textbf{Step 2. Collect the link exchanges.}\par\nobreak\noindent
For each product $r\notin\{j,k\}$, define
\[
(\mathbf a_j)_r=\max\{|v_{rj}|-|v_{rk}|,0\},\qquad
(\mathbf a_k)_r=\max\{|v_{rk}|-|v_{rj}|,0\}.
\]
Set both vectors to zero at $j$ and $k$. Sorting transfers $(\mathbf a_k)_r$ units of weight from $r$--$k$ to $r$--$j$ in $\overline{\mathbf V}$. Each unit transferred contributes $(y_j-y_k)x_r+y_r(x_j-x_k)$ to \eqref{eq:app-js-kernel}, counting both symmetric entries of each link. Summing over $r$ gives
\[
(y_j-y_k)\,\mathbf a_k^\top\mathbf x
+(x_j-x_k)\,\mathbf a_k^\top\mathbf y.
\]
To evaluate these two differences, subtract row $k$ from row $j$ in $(\mathbf I-\overline{\mathbf V})\mathbf x=\mathbf e_i$ and in $(\mathbf I-\overline{\mathbf V}')\mathbf y=\mathbf e_H$. At $j$ and $k$, $\mathbf e_i$ has two zeros, and $\mathbf e_H$ has either two zeros ($H=A$) or two ones ($H=B$). The right-hand sides therefore cancel in both row differences. Link $j$--$k$ retains its weight $v_{jk}>0$. Before sorting, the link-strength differences are $\mathbf a_j-\mathbf a_k$. After sorting, they are $\mathbf a_j+\mathbf a_k$. Hence
\begin{equation}
(1+v_{jk})(x_j-x_k)=(\mathbf a_j-\mathbf a_k)^\top\mathbf x,\qquad
(1+v_{jk})(y_j-y_k)=(\mathbf a_j+\mathbf a_k)^\top\mathbf y.
\label{eq:app-js-response}
\end{equation}

\par\smallskip\noindent\textbf{Step 3. Determine the sign.}\par\nobreak\noindent
Substituting \eqref{eq:app-js-response} cancels the two terms involving $(\mathbf a_k^\top\mathbf x)(\mathbf a_k^\top\mathbf y)$, leaving
\begin{equation}
\begin{aligned}
(1+v_{jk})\bigl[|\ell_i^H(\mathbf V')|-|\ell_i^H(\mathbf V)|\bigr]
={}&(\mathbf a_k^\top\mathbf x)(\mathbf a_j^\top\mathbf y)
   +(\mathbf a_j^\top\mathbf x)(\mathbf a_k^\top\mathbf y).
\end{aligned}
\label{eq:app-js-resolvent}
\end{equation}
All four inner products are nonnegative because $\mathbf a_j$ and $\mathbf a_k$ are entrywise nonnegative by construction and $\mathbf x$ and $\mathbf y$ are entrywise positive by Step~1. Under strict sorting, some product initially has a stronger link to $j$ and another has a stronger link to $k$. Each of $\mathbf a_j$ and $\mathbf a_k$ then has a positive entry, making all four inner products strictly positive. Dividing by $1+v_{jk}>0$ gives the claimed market comparison.
\end{proof}

\subsection{Proof of Proposition~\ref{prop:joint-sorting-markups}}
\begin{proof}
Let $P$ and $Q$ be the merging portfolios, with $S=P\cup Q\subseteq A$. With marginal costs fixed, \eqref{eq:app-post-merger-propagation} gives $\Delta\boldsymbol\mu=\mathbf L(\mathbf V^{\mathrm{post}})\mathbf h$, with local pricing pressures $\mathbf h=\Delta\mathbf V\boldsymbol\mu^{\mathrm{pre}}$. Write $\mathbf h'$ for the corresponding pressures under $\mathbf G'$.

For either portfolio $O\in\{P,Q\}$, $\mathbf G_{OO}=(g_{ir})_{i,r\in O}$ is the demand matrix restricted to rows and columns indexed by products in $O$. Write $\mathbf I_O$ for the $|O|\times|O|$ identity matrix and $\boldsymbol\mu_O^{\mathrm{pre}}$ and $\mathbf q_O^{\mathrm{pre}}$ for the vectors of pre-merger markups and quantities of those products. The matrix $2\mathbf G_{OO}$ is symmetric and entrywise nonnegative because the products in $O$ are substitutes. The principal submatrix $\mathbf I_O-2\mathbf G_{OO}$ of $\mathbf I-2\mathbf G$ is positive definite, giving $\rho(2\mathbf G_{OO})=\lambda_{\max}(2\mathbf G_{OO})<1$. Using the first-order conditions \eqref{equationFOC} and the Neumann series gives the entrywise bound
\[
\boldsymbol\mu_O^{\mathrm{pre}}
=2(\mathbf I_O-2\mathbf G_{OO})^{-1}\mathbf q_O^{\mathrm{pre}}
=2\sum_{\nu=0}^{\infty}(2\mathbf G_{OO})^\nu\mathbf q_O^{\mathrm{pre}}
\geq 2\mathbf q_O^{\mathrm{pre}}>\mathbf 0.
\]
The merger internalizes each link $i$--$r$ with $i\in P$ and $r\in Q$. The local pricing pressures $\mathbf h=\Delta\mathbf V\boldsymbol\mu^{\mathrm{pre}}$ are
\[
h_i=
\begin{cases}
\displaystyle\sum_{r\in Q}g_{ir}\mu_r^{\mathrm{pre}}, & i\in P,\\[4pt]
\displaystyle\sum_{r\in P}g_{ir}\mu_r^{\mathrm{pre}}, & i\in Q,\\[4pt]
0, & i\notin S.
\end{cases}
\]
Every sum is positive because $g_{ir}>0$ between the merging portfolios. Sorting in $B$ preserves these links in $A$. The hypothesis $\mu_r'^{\mathrm{pre}}\geq\mu_r^{\mathrm{pre}}$ for every insider therefore gives $h_i'\geq h_i>0$ for $i\in S$. Both pressure vectors are zero outside $S$.

The merger within $A$ leaves the ownership of the sorted products unchanged. Lemma~\ref{lem:joint-sorting-feedback}, applied under post-merger ownership, gives
$|\ell_i^H(\mathbf V'^{\mathrm{post}})|\geq|\ell_i^H(\mathbf V^{\mathrm{post}})|$ for every insider $i$ and market $H\in\{A,B\}$. By Lemma~\ref{lem:balanced-multipliers}, these multipliers are positive in $A$ and negative in $B$. Multiplying each multiplier by its local pressure and summing gives
\[
|\Delta\mu_H'|
=\sum_{i\in S}h_i'|\ell_i^H(\mathbf V'^{\mathrm{post}})|
\geq\sum_{i\in S}h_i|\ell_i^H(\mathbf V^{\mathrm{post}})|
=|\Delta\mu_H|.
\]
Under strict sorting, every multiplier magnitude increases strictly and every insider receives positive pressure. The aggregate increase in $A$ and the aggregate reduction in $B$ are then both strictly larger in magnitude.
\end{proof}

\subsection{Proof of Lemma~\ref{lem:sorting-price-reductions}}
\begin{proof}
The two networks have the same pre-merger quantities and within-portfolio demand links for each merging portfolio in $A$. The portfolio first-order conditions in the proof of Proposition~\ref{prop:joint-sorting-markups} then give the same pre-merger insider markups. The newly internalized links also coincide, giving a common vector $\mathbf h=\Delta\mathbf V\boldsymbol\mu^{\mathrm{pre}}$ of local pricing pressures, positive on $S$ and zero elsewhere. Let $\overline{\mathbf L}$ and $\overline{\mathbf L}'$ be the transformed post-merger multiplier matrices before and after sorting, respectively, as in the proof of Lemma~\ref{lem:joint-sorting-feedback}. Since $\mathbf D\mathbf h=\mathbf h$, the sign-adjusted markup changes are
\[
\mathbf x=\mathbf D\Delta\boldsymbol\mu=\overline{\mathbf L}\mathbf h,\qquad
\mathbf x'=\mathbf D\Delta\boldsymbol\mu'=\overline{\mathbf L}'\mathbf h.
\]
Both vectors are entrywise positive because the multiplier matrices are entrywise positive and $\mathbf h$ has positive entries on $S$. For each product in $B$, the sign adjustment gives the magnitude of its markup reduction. The desired comparison is therefore $x'_j-x'_k\geq |x_j-x_k|$.

Let $U=N\setminus\{j,k\}$. For each $s\in U$, write $w_s=|v_{sj}^{\mathrm{post}}|-|v_{sk}^{\mathrm{post}}|$ for the difference in strength between links $s$--$j$ and $s$--$k$. Sorting assigns the stronger link to $j$, replacing $w_s$ by $|w_s|$, and preserves the weight $v_{jk}^{\mathrm{post}}>0$ of link $j$--$k$. Subtracting the markup equation for $k$ from that for $j$ in each transformed network cancels the direct pressures $h_j=h_k=0$ and gives
\[
\begin{aligned}
(1+v_{jk}^{\mathrm{post}})(x_j-x_k)   &=\sum_{s\in U} w_s x_s,\\
(1+v_{jk}^{\mathrm{post}})(x'_j-x'_k)&=\sum_{s\in U}|w_s|x'_s.
\end{aligned}
\]
The sorted gap thus uses nonnegative weights. To compare the two sums, it suffices to show that $x'_r\geq x_r$ for each $r\in U$.

For $r\in U$, repeat the calculation leading to \eqref{eq:app-js-resolvent} with $\mathbf h$ as the input and $\mathbf e_r$ selecting the response at $r$. Both vectors vanish at $j$ and $k$, as required for the row subtraction. With $\mathbf a_j$ and $\mathbf a_k$ defined from $\mathbf V^{\mathrm{post}}$ as in the proof of Lemma~\ref{lem:joint-sorting-feedback}, this gives
\[
(1+v_{jk}^{\mathrm{post}})(x'_r-x_r)
=(\mathbf a_k^\top\mathbf x)(\overline{\mathbf L}'\mathbf a_j)_r
 +(\mathbf a_j^\top\mathbf x)(\overline{\mathbf L}'\mathbf a_k)_r
\geq 0.
\]
Every factor is nonnegative because $\mathbf a_j$ and $\mathbf a_k$ are entrywise nonnegative and $\mathbf x$ and $\overline{\mathbf L}'$ are entrywise positive.

It follows that
\[
\sum_{s\in U}|w_s|x'_s
\geq\sum_{s\in U}|w_s|x_s
\geq\left|\sum_{s\in U}w_s x_s\right|.
\]
The second inequality is the triangle inequality. Under strict sorting, some $w_s$ are positive and others are negative. As each $x_s>0$, the sum inside the absolute value contains terms of both signs, making the triangle inequality strict. Dividing by $1+v_{jk}^{\mathrm{post}}>0$ and using $d_j=d_k=-1$ yields $\Delta\mu_k'-\Delta\mu_j'\geq|\Delta\mu_k-\Delta\mu_j|$, strictly under strict sorting.
\end{proof}

\subsection{Proof of Proposition~\ref{prop:cs-quantity-alignment}}
\begin{proof}
As in the proof of Lemma~\ref{lem:sorting-price-reductions}, the two networks generate the same local pricing pressures $\mathbf h=\Delta\mathbf V\boldsymbol\mu^{\mathrm{pre}}$. Varying $\eta$ reallocates quantity between $j$ and $k$ in market $B$. The quantities and demand links within each merging portfolio in $A$ stay fixed, so its pre-merger markups and hence $\mathbf h$ are independent of $\eta$. Equation~\eqref{eq:app-post-merger-propagation} gives
\[
\Delta\boldsymbol\mu=\mathbf L(\mathbf V^{\mathrm{post}})\mathbf h,\qquad
\Delta\boldsymbol\mu'=\mathbf L(\mathbf V'^{\mathrm{post}})\mathbf h.
\]

Both post-merger networks are fixed as $\eta$ varies, making each vector of markup changes independent of $\eta$. Marginal costs are unchanged by the merger, so price changes equal markup changes. Under $\mathbf G$, equation~\eqref{eq:demand} gives $\Delta\mathbf q=-\tfrac12(\mathbf I-2\mathbf G)\Delta\boldsymbol\mu$, also independent of $\eta$. Substituting $\mathbf q^{\mathrm{post}}=\mathbf q^{\mathrm{pre}}+\Delta\mathbf q$ into \eqref{eq:cs-midpoint} gives
\[
\Delta\mathrm{CS}(\eta; \mathbf G)
=-\mathbf q^{\mathrm{pre}}(\eta)^\top\Delta\boldsymbol\mu
 -\tfrac12\Delta\mathbf q^\top\Delta\boldsymbol\mu.
\]
Only the pre-merger quantities at $j$ and $k$ in the first term vary with $\eta$. The same calculation applies under $\mathbf G'$.

Take two admissible values $\eta_2>\eta_1$. Under $\mathbf G$, pre-merger quantity falls by $\eta_2-\eta_1$ at $j$ and rises by the same amount at $k$. Under $\mathbf G'$, the transfer runs from $k$ to $j$. Substituting these transfers into \eqref{eq:cs-midpoint} gives
\begin{align}
\frac{\Delta\mathrm{CS}(\eta_2; \mathbf G)-\Delta\mathrm{CS}(\eta_1; \mathbf G)}{\eta_2-\eta_1}
&=\Delta\mu_j-\Delta\mu_k,\notag\\
\frac{\Delta\mathrm{CS}(\eta_2; \mathbf G')-\Delta\mathrm{CS}(\eta_1; \mathbf G')}{\eta_2-\eta_1}
&=\Delta\mu_k'-\Delta\mu_j'.
\label{eq:app-qa-affine}
\end{align}
By Lemma~\ref{lem:sorting-price-reductions}, the second slope is at least $|\Delta\mu_j-\Delta\mu_k|$ and hence at least the first slope. Under strict sorting, the second slope exceeds the first. This proves both claims.
\end{proof}

\subsection{Proof of Proposition~\ref{prop:majorization-welfare-intervals}}
\begin{proof}[\textup{Proof}]
It suffices to express each surplus change at $\mathbf Y$ as a weighted average of surplus changes attainable at $\mathbf Y'$.
Number the firms in $B$ locally by $f=1,\ldots,m_B$ and the product types by $r=1,\ldots,d$. Thus $q_{fr}$ and $q'_{fr}$ are the pre-merger quantities of firm $f$'s type-$r$ product in $\mathbf Y$ and $\mathbf Y'$, respectively.

Fix $\mathbf X\in\mathcal X$. The merger internalizes only links between the merging portfolios in $A$. By \eqref{equationFOC}, the pre-merger markups on those products depend only on their quantities and within-portfolio demand links. These are fixed across $\mathbf X$ and $\mathbf Y$, as are the newly internalized links. Hence the local pricing pressures $\mathbf h=\Delta\mathbf V\boldsymbol\mu^{\mathrm{pre}}$ are fixed. Write $\mathbf V^{\mathrm{post}}(\mathbf X)$ for the post-merger virtual network induced by $\mathbf G(\mathbf X)$. Equations~\eqref{eq:app-post-merger-propagation} and \eqref{eq:demand} give
\[
\Delta\mathbf p(\mathbf X)=\mathbf L\bigl(\mathbf V^{\mathrm{post}}(\mathbf X)\bigr)\mathbf h,
\qquad
\Delta\mathbf q(\mathbf X)=-\tfrac12\bigl[\mathbf I-2\mathbf G(\mathbf X)\bigr]\Delta\mathbf p(\mathbf X).
\]
Neither change depends on $\mathbf Y$. Let $\Delta p_{fr}(\mathbf X)$ denote the price change for product $(f,r)$. With marginal costs unchanged, the midpoint formula \eqref{eq:cs-midpoint} gives
\[
\begin{aligned}
\Delta\mathrm{CS}(\mathbf X;\mathbf Y)
={}&-(\mathbf q_A^{\mathrm{pre}})^\top\Delta\mathbf p_A(\mathbf X)
    -\tfrac12\Delta\mathbf q(\mathbf X)^\top\Delta\mathbf p(\mathbf X)\\
   &-\sum_{f=1}^{m_B}\sum_{r=1}^d q_{fr}\,\Delta p_{fr}(\mathbf X).
\end{aligned}
\]
Only the last sum depends on $\mathbf Y$, and it is linear in the quantities $q_{fr}$. The surplus change is thus affine in $\mathbf Y$.

Let $\pi$ permute the firms in $B$, with $(\mathbf P_\pi\mathbf Y')_{fr}=q'_{\pi(f),r}$. At $(\mathbf X,\mathbf P_\pi\mathbf Y')$, firm $f$ has the quantity profile of firm $\pi(f)$ in $\mathbf Y'$ and retains its own block $\mathbf X_f$ of cross-market links. Relabeling $f$ as $\pi(f)$ restores the row order of $\mathbf Y'$ and moves the entire link block with the firm. The relabeled matrix $\mathbf X^\pi$ therefore satisfies $(\mathbf X^\pi)_{\pi(f)}=\mathbf X_f$ for each $f$. Portfolio symmetry preserves within-market demand and ownership under this relabeling. Link signs and positive definiteness are unchanged, giving $\mathbf X^\pi\in\mathcal X$. Uniform admissibility of $\mathbf Y'$ makes the relabeled outcome feasible. Since relabeling also preserves surplus,
\[
\Delta\mathrm{CS}(\mathbf X;\mathbf P_\pi\mathbf Y')
=\Delta\mathrm{CS}(\mathbf X^\pi;\mathbf Y')\in\mathcal I(\mathbf Y').
\]

By majorization and the Birkhoff--von Neumann theorem \citep[Theorem~2.A.2]{MarshallOlkinArnold2011}, $\mathbf Y=\sum_\pi\lambda_\pi\mathbf P_\pi\mathbf Y'$ for nonnegative weights that sum to one. Affinity and the relabeling identity give
\[
\Delta\mathrm{CS}(\mathbf X;\mathbf Y)
=\sum_\pi\lambda_\pi\,\Delta\mathrm{CS}(\mathbf X^\pi;\mathbf Y')
\in\mathcal I(\mathbf Y').
\]
This holds for every $\mathbf X\in\mathcal X$. Since $\mathcal I(\mathbf Y')$ is a closed interval, it also contains the infimum and supremum over $\mathbf X$, proving $\mathcal I(\mathbf Y)\subseteq\mathcal I(\mathbf Y')$.
\end{proof}

\subsection{Proof of Corollary~\ref{cor:average-soda-price-bias}}
\begin{proof}
In the correct post-merger network, write $\ell_{ij}$ for the markup multiplier from product $j$ to product $i$ and $\ell_i^A=\ell_{1i}+\ell_{2i}$ for its aggregate effect on soda markups. Hats denote the corresponding multipliers in the simplified network. Lemma~\ref{lem:balanced-multipliers} gives positive multipliers within markets and negative multipliers across markets in the correct network. The same signs hold in the simplified network. After the sign change used in that lemma's proof, omitting the additional internalization reduces the weight of link $2$--$3$ from $2\beta_2$ to $\beta_2$. All off-diagonal entries remain positive, and the spectral radius stays below one by entrywise comparison with the transformed correct network. The same Neumann-series argument now applies.

The two post-merger systems have the same markup shifter and differ by $\widehat{\mathbf V}^{\mathrm{post}}-\mathbf V^{\mathrm{post}}=\beta_2\mathbf M_{23}$. Applying the propagation identity of Proposition~\ref{prop:merger_reduced} in each direction and summing over the two sodas gives
\[
\begin{aligned}
\frac{\widehat\mu_A^{\mathrm{post}}-\mu_A^{\mathrm{post}}}{\beta_2}
&=\ell_2^A\widehat\mu_3^{\mathrm{post}}+\ell_3^A\widehat\mu_2^{\mathrm{post}}\\
&=\widehat\ell_2^A\mu_3^{\mathrm{post}}+\widehat\ell_3^A\mu_2^{\mathrm{post}}.
\end{aligned}
\]

For the cutoff, use the first line. The simplified merger internalizes only link $1$--$2$, giving
\[
\widehat\mu_i^{\mathrm{post}}=\mu_i^{\mathrm{pre}}+
\alpha\bigl(\widehat\ell_{i2}\mu_1^{\mathrm{pre}}+
             \widehat\ell_{i1}\mu_2^{\mathrm{pre}}\bigr),\qquad i=2,3.
\]
Each pre-merger soda markup enters $\widehat\mu_2^{\mathrm{post}}$ positively and $\widehat\mu_3^{\mathrm{post}}$ negatively. Since $\ell_2^A>0>\ell_3^A$, both soda coefficients in the first line are negative. The coefficient on $\mu_3^{\mathrm{pre}}$ is $\ell_2^A>0$. Dividing by this coefficient gives \eqref{eq:average-soda-price-bias}, with equality at the cutoff. The two positive cutoff weights depend only on the three link strengths.

For the comparative statics, use the second line. Under full ownership, $\mathbf V^{\mathrm{post}}=2\mathbf G$ and $\boldsymbol\mu^{\mathrm{post}}=\mathbf L(2\mathbf G)\boldsymbol\theta-\mathbf c/2$. Higher $\theta_B$ raises the chip markup and lowers the soda markups. Higher $\theta_A$ has the reverse effects. With $\widehat\ell_2^A>0>\widehat\ell_3^A$, the bias strictly rises with $\theta_B$ and strictly falls with $\theta_A$. The cost coefficients in the bias are $-\beta_2\widehat\ell_3^A/2>0$ for $c_A$ and $-\beta_2\widehat\ell_2^A/2<0$ for $c_B$.
\end{proof}

\subsection{Proof of Proposition~\ref{prop:HHI_summary}}
\begin{proof}
At each $g_{12}>0$, the merger increases the weight of link $1$--$2$ by $g_{12}$ and leaves marginal costs fixed. Using the post-merger multipliers in \eqref{eq:app-post-merger-propagation} gives
\[
\Delta\boldsymbol\mu
=g_{12}\mathbf L(\mathbf V^{\mathrm{post}})
\bigl(\mu_2^{\mathrm{pre}}\mathbf e_1+\mu_1^{\mathrm{pre}}\mathbf e_2\bigr).
\]
Both multiplier matrices remain bounded as $g_{12}\rightarrow0$. To see this, apply the sign change from Lemma~\ref{lem:balanced-multipliers} to each virtual network. Fix any admissible positive value of $g_{12}$. As the link strength falls toward zero, the entries of both transformed matrices weakly decrease. Each spectral radius is bounded above by its value at the fixed link strength, which is strictly below one. The pre-merger markup shifter is bounded, which also bounds pre-merger markups and quantities. Since the two networks differ only by $g_{12}$ in entries $(1,2)$ and $(2,1)$, the identity
\[
\mathbf L(\mathbf V^{\mathrm{post}})-\mathbf L(\mathbf V^{\mathrm{pre}})
=\mathbf L(\mathbf V^{\mathrm{post}})\Delta\mathbf V\,\mathbf L(\mathbf V^{\mathrm{pre}})
\]
shows that their multipliers differ by $O(g_{12})$.

The markup change is $O(g_{12})$, as is the quantity change by \eqref{eq:demand}. The midpoint formula \eqref{eq:cs-midpoint} and the definition of $L_i^{\mathrm{pre}}$ now give
\[
\begin{aligned}
\Delta\mathrm{CS}
&=-(\mathbf q^{\mathrm{pre}})^\top\Delta\boldsymbol\mu+O(g_{12}^2)\\
&=-g_{12}\bigl(L_1^{\mathrm{pre}}\mu_2^{\mathrm{pre}}
                 +L_2^{\mathrm{pre}}\mu_1^{\mathrm{pre}}\bigr)+O(g_{12}^2).
\end{aligned}
\]
The single-product first-order conditions \eqref{equationFOC} give $\mu_i^{\mathrm{pre}}=2q_i^{\mathrm{pre}}$ for $i=1,2$. Substituting these markups and using \eqref{eq:delta-hhi-elementary} yields \eqref{eq:hhi-consumer-surplus}. Division by $(Q_A^{\mathrm{pre}})^2$ preserves the remainder order because $Q_A^{\mathrm{pre}}$ is bounded away from zero.
\end{proof}

\subsection{Proof of Proposition~\ref{prop:market-size-information}}
\begin{proof}[\textup{Proof}]
Both insiders initially sell one unit and have markup $2$ by \eqref{equationFOC}. The merger generates local pressure $2g_{12}$ at each insider and zero elsewhere. Symmetry and positive within-market multipliers give $\Delta\mu_2=\Delta\mu_1>0$. For $\{i,j\}=\{3,4\}$, write $u_i=(\beta_i+g_{34}\beta_j)/(1-g_{34}^2)$. Solving the two outsider pricing equations and substituting into either insider equation gives
\[
\Delta\mu_i=-2u_i\Delta\mu_1\quad(i=3,4),\qquad
\Delta\mu_1=\frac{2g_{12}}{1-2g_{12}-2(\beta_3u_3+\beta_4u_4)}.
\]
These changes are independent of market size. Each insider's post-merger quantity is $(\tfrac12-g_{12})(2+\Delta\mu_1)$, and each outsider's quantity changes by $\Delta\mu_i/2$. With fixed shares $\omega_i=q_i^{\mathrm{pre}}/Q_B^{\mathrm{pre}}$, the midpoint formula \eqref{eq:cs-midpoint} gives
\[
\begin{aligned}
\Delta\mathrm{CS}(\beta_3,\beta_4)
={}&-(2-2g_{12})\Delta\mu_1
-\bigl(\tfrac12-g_{12}+u_3^2+u_4^2\bigr)(\Delta\mu_1)^2\\
&+Q_B^{\mathrm{pre}}\,2(\omega_3u_3+\omega_4u_4)\Delta\mu_1 .
\end{aligned}
\]
Each candidate thus gives a straight line in $Q_B^{\mathrm{pre}}$. Raising either $\beta_i$ raises both $u_3$ and $u_4$ and reduces the positive denominator of $\Delta\mu_1$. Since $0<g_{12},g_{34}<1/2$, these increases lower the intercept and raise the slope.

Each of the four alternatives changes just one entry of $(\beta_0,\beta_0)$. Each line crosses the baseline line once at a positive market size. Let $Q_-$ and $Q_+$ be the smallest and largest of these four crossing points. Below $Q_-$, both $\beta_+$ alternatives lie below the baseline and both $\beta_-$ alternatives lie above it. Above $Q_+$, all four comparisons reverse.

To rank the alternatives on each side of the baseline, take two strengths $x>y$. Exchanging $(\beta_3,\beta_4)=(x,y)$ with $(y,x)$ interchanges $u_3$ and $u_4$ and preserves $\Delta\mu_1$ and the intercept. Only the quantity-weighted slope changes. Using $u_3-u_4=(x-y)/(1+g_{34})$ at $(x,y)$ gives
\[
\Delta\mathrm{CS}(x,y)-\Delta\mathrm{CS}(y,x)
=2Q_B^{\mathrm{pre}}\Delta\mu_1(\omega_3-\omega_4)
  \frac{x-y}{1+g_{34}}>0 .
\]
Product~$3$ has the larger quantity share, and assigning it the stronger link gives the larger surplus change. Among the two $\beta_+$ alternatives, the larger surplus change is $\Delta\mathrm{CS}(\beta_+,\beta_0)$, which belongs to $\mathcal I_4$. Among the two $\beta_-$ alternatives, it is $\Delta\mathrm{CS}(\beta_0,\beta_-)$, which belongs to $\mathcal I_3$. Together with the comparisons to the baseline, these inequalities give the stated rankings of the minima and maxima.
\end{proof}

\bibliographystyle{plainnat-no-links}
\bibliography{references}

@unpublished{CarvalhoDengLecceseLoseto2026,
  author      = {Carvalho, Athos and Deng, Shanglyu and Leccese, Mario and Loseto, Marco},
  title       = {Diversion Networks and Horizontal Acquisitions},
  year        = {2026},
  note        = {Working paper},

  url         = {https://marioleccese.github.io/personal-web/CDLL.pdf}
}

@article{LaFrance1985,
  author      = {LaFrance, Jeffrey T.},
  title       = {Linear demand functions in theory and practice},
  journal     = {Journal of Economic Theory},
  number      = {1},
  volume      = {37},
  pages       = {147--166},
  year        = {1985},
  publisher   = {Elsevier}
}

@article{AmirEricksonJin2017,
  author      = {Amir, Rabah and Erickson, Philip and Jin, Jim},
  title       = {On the microeconomic foundations of linear demand for differentiated products},
  journal     = {Journal of Economic Theory},
  volume      = {169},
  pages       = {641--665},
  year        = {2017},
  publisher   = {Elsevier}
}

@article{NockeSchutz2017,
  author      = {Nocke, Volker and Schutz, Nicolas},
  title       = {Quasi-linear integrability},
  journal     = {Journal of Economic Theory},
  volume      = {169},
  pages       = {603--628},
  year        = {2017},
  publisher   = {Elsevier}
}

@article{AshenfelterHoskenWeinberg2013,
  author      = {Ashenfelter, Orley C. and Hosken, Daniel S. and Weinberg, Matthew C.},
  title       = {The Price Effects of a Large Merger of Manufacturers: A Case Study of {Maytag-Whirlpool}},
  journal     = {American Economic Journal: Economic Policy},
  number      = {1},
  volume      = {5},
  pages       = {239--261},
  year        = {2013}
}

@incollection{AskerNocke2021,
  author      = {Asker, John and Nocke, Volker},
  title       = {Collusion, Mergers, and Related Antitrust Issues},
  booktitle   = {Handbook of Industrial Organization},
  editor      = {Ho, Kate and Horta{\c{c}}su, Ali and Lizzeri, Alessandro},
  volume      = {5},
  chapter     = {12},
  pages       = {177--279},
  publisher   = {Elsevier},
  year        = {2021}
}

@article{Ballester2006,
  author      = {Ballester, Coralio and Calv{\'o}-Armengol, Antoni and Zenou, Yves},
  title       = {Who's Who in Networks. {Wanted}: The Key Player},
  journal     = {Econometrica},
  number      = {5},
  volume      = {74},
  pages       = {1403--1417},
  year        = {2006}
}

@article{BritoRibeiroVasconcelos2014,
  author      = {Brito, Duarte and Ribeiro, Ricardo and Vasconcelos, Helder},
  title       = {Measuring Unilateral Effects in Partial Horizontal Acquisitions},
  journal     = {International Journal of Industrial Organization},
  volume      = {33},
  pages       = {22--36},
  year        = {2014}
}

@article{Choi2008,
  author      = {Choi, Jay Pil},
  title       = {Mergers with Bundling in Complementary Markets},
  journal     = {Journal of Industrial Economics},
  number      = {3},
  volume      = {56},
  pages       = {553--577},
  year        = {2008}
}

@article{EdererPellegrino2025,
  author      = {Ederer, Florian and Pellegrino, Bruno},
  title       = {A Tale of Two Networks: Common Ownership and Product Market Rivalry},
  journal     = {Review of Economic Studies},
  number      = {3},
  volume      = {93},
  pages       = {1746--1788},
  year        = {2026}
}

@article{Ershov2025,
  author      = {Ershov, Daniel and Lalibert{\'e}, Jean-William and Marcoux, Mathieu and Orr, Scott},
  title       = {Estimating Complementarity with Large Choice Sets: An Application to Mergers},
  journal     = {RAND Journal of Economics},
  number      = {4},
  volume      = {56},
  pages       = {689--707},
  year        = {2025}
}

@article{GaleottiGolubGoyalTalamasTamuz2026,
  author      = {Galeotti, Andrea and Golub, Benjamin and Goyal, Sanjeev and Talam{\`a}s, Eduard and Tamuz, Omer},
  title       = {Robust Market Interventions},
  journal     = {Journal of Political Economy},
  year        = {2026},
  note        = {Forthcoming},
  url         = {https://arxiv.org/abs/2411.03026}
}

@article{Harary1953,
  author      = {Harary, Frank},
  title       = {On the Notion of Balance of a Signed Graph},
  journal     = {Michigan Mathematical Journal},
  number      = {2},
  volume      = {2},
  pages       = {143--146},
  year        = {1953}
}

@article{Harary1957,
  author      = {Harary, Frank},
  title       = {Structural Duality},
  journal     = {Behavioral Science},
  volume      = {2},
  number      = {4},
  pages       = {255--265},
  year        = {1957},
  doi         = {10.1002/bs.3830020403}
}

@article{JaffeWeyl2013,
  author      = {Jaffe, Sonia and Weyl, E. Glen},
  title       = {The First-Order Approach to Merger Analysis},
  journal     = {American Economic Journal: Microeconomics},
  number      = {4},
  volume      = {5},
  pages       = {188--218},
  year        = {2013}
}

@article{NockeSchutz2018b,
  author      = {Nocke, Volker and Schutz, Nicolas},
  title       = {Multiproduct-Firm Oligopoly: An Aggregative Games Approach},
  journal     = {Econometrica},
  number      = {2},
  volume      = {86},
  pages       = {523--557},
  year        = {2018}
}

@article{NockeSchutz2025a,
  author      = {Nocke, Volker and Schutz, Nicolas},
  title       = {An Aggregative Games Approach to Merger Analysis in Multiproduct-Firm Oligopoly},
  journal     = {RAND Journal of Economics},
  number      = {3},
  volume      = {56},
  pages       = {233--250},
  year        = {2025}
}

@article{NockeWhinston2022,
  author      = {Nocke, Volker and Whinston, Michael D.},
  title       = {Concentration Thresholds for Horizontal Mergers},
  journal     = {American Economic Review},
  number      = {6},
  volume      = {112},
  pages       = {1915--1948},
  year        = {2022}
}

@article{OBrienSalop2000,
  author      = {O'Brien, Daniel P. and Salop, Steven C.},
  title       = {Competitive Effects of Partial Ownership: Financial Interest and Corporate Control},
  journal     = {Antitrust Law Journal},
  number      = {3},
  volume      = {67},
  pages       = {559--614},
  year        = {2000}
}

@article{Pellegrino2024,
  author      = {Pellegrino, Bruno},
  title       = {Product Differentiation and Oligopoly: A Network Approach},
  journal     = {American Economic Review},
  number      = {4},
  volume      = {115},
  pages       = {1170--1225},
  year        = {2025}
}

@article{Quint2014,
  author      = {Quint, Daniel},
  title       = {Imperfect Competition with Complements and Substitutes},
  journal     = {Journal of Economic Theory},
  volume      = {152},
  pages       = {266--290},
  year        = {2014}
}

@article{UshchevZenou2018,
  author      = {Ushchev, Philip and Zenou, Yves},
  title       = {Price Competition in Product Variety Networks},
  journal     = {Games and Economic Behavior},
  volume      = {110},
  pages       = {226--247},
  year        = {2018}
}

@incollection{Whinston2007,
  author      = {Whinston, Michael D.},
  title       = {Antitrust Policy toward Horizontal Mergers},
  booktitle   = {Handbook of Industrial Organization},
  editor      = {Armstrong, Mark and Porter, Robert},
  volume      = {3},
  chapter     = {36},
  pages       = {2369--2440},
  publisher   = {Elsevier},
  year        = {2007}
}

@incollection{Nalebuff2000,
  author      = {Nalebuff, Barry},
  title       = {Competing against Bundles},
  booktitle   = {Incentives, Organization, and Public Economics: Papers in Honour of {Sir James Mirrlees}},
  editor      = {Hammond, Peter J. and Myles, Gareth D.},
  publisher   = {Oxford University Press},
  pages       = {323--335},
  year        = {2000}
}

@article{EconomidesSalop1992,
  author      = {Economides, Nicholas and Salop, Steven C.},
  title       = {Competition and Integration among Complements, and Network Market Structure},
  journal     = {Journal of Industrial Economics},
  number      = {1},
  volume      = {40},
  pages       = {105--123},
  year        = {1992}
}

@article{Ballester2010,
  author      = {Ballester, Coralio and Calv{\'o}-Armengol, Antoni and Zenou, Yves},
  title       = {Delinquent Networks},
  journal     = {Journal of the European Economic Association},
  number      = {1},
  volume      = {8},
  pages       = {34--61},
  year        = {2010}
}

@article{SunZhaoZhou2023,
  author      = {Sun, Yang and Zhao, Wei and Zhou, Junjie},
  title       = {Structural Interventions in Networks},
  journal     = {International Economic Review},
  number      = {4},
  volume      = {64},
  pages       = {1533--1563},
  year        = {2023}
}

@unpublished{NockeSchutz2026,
  author      = {Nocke, Volker and Schutz, Nicolas},
  title       = {Oligopoly, Complementarities, and Transformed Potentials},
  year        = {2026},
  note        = {Revised working paper},

  url         = {https://www.volkernocke.com/NS-OCTraPot.pdf}
}

@article{BelhajBervoetsDeroian2016,
  author      = {Belhaj, Mohamed and Bervoets, Sebastian and Dero{\"i}an, Fr{\'e}d{\'e}ric},
  title       = {Efficient Networks in Games with Local Complementarities},
  journal     = {Theoretical Economics},
  number      = {1},
  volume      = {11},
  pages       = {357--380},
  year        = {2016}
}

@article{ThomassenEtAl2017,
  author      = {Thomassen, {\O}yvind and Smith, Howard and Seiler, Stephan and Schiraldi, Pasquale},
  title       = {Multi-Category Competition and Market Power: A Model of Supermarket Pricing},
  journal     = {American Economic Review},
  number      = {8},
  volume      = {107},
  pages       = {2308--2351},
  year        = {2017}
}

@book{MarshallOlkinArnold2011,
  author    = {Marshall, Albert W. and Olkin, Ingram and Arnold, Barry C.},
  title     = {Inequalities: Theory of Majorization and Its Applications},
  year      = {2011},
  edition   = {2nd},
  publisher = {Springer},
  doi       = {10.1007/978-0-387-68276-1}
}

@techreport{NockeSato2026,
  author      = {Nocke, Volker and Sato, Susumu},
  title       = {Oligopoly with Mixed Bundling},
  institution = {CEPR},
  type        = {Discussion Paper},
  number      = {22164},
  year        = {2026},

  url         = {https://cepr.org/publications/dp22164}
}

@article{Beggs1994,
  author      = {Beggs, Alan W.},
  title       = {Mergers and Malls},
  journal     = {Journal of Industrial Economics},
  volume      = {42},
  number      = {4},
  pages       = {419--428},
  year        = {1994}
}

@article{ElliottGaleotti2019,
  author      = {Elliott, Matthew and Galeotti, Andrea},
  title       = {The Role of Networks in Antitrust Investigations},
  journal     = {Oxford Review of Economic Policy},
  volume      = {35},
  number      = {4},
  pages       = {614--637},
  year        = {2019}
}

@article{Weisman2005,
  author      = {Weisman, Dennis L.},
  title       = {Market Concentration, Multi-Market Participation and Mergers in Network Industries},
  journal     = {Review of Network Economics},
  volume      = {4},
  number      = {2},
  pages       = {129--141},
  year        = {2005}
}

@article{ZhangZhang2006,
  author      = {Zhang, Anming and Zhang, Yimin},
  title       = {Rivalry between Strategic Alliances},
  journal     = {International Journal of Industrial Organization},
  volume      = {24},
  number      = {2},
  pages       = {287--301},
  year        = {2006}
}

@article{BranderEaton1984,
  author      = {Brander, James A. and Eaton, Jonathan},
  title       = {Product Line Rivalry},
  journal     = {American Economic Review},
  volume      = {74},
  number      = {3},
  pages       = {323--334},
  year        = {1984}
}

@article{LinZhou2013,
  author      = {Lin, Ping and Zhou, Wen},
  title       = {The Effects of Competition on the {R\&D} Portfolios of Multiproduct Firms},
  journal     = {International Journal of Industrial Organization},
  volume      = {31},
  number      = {1},
  pages       = {83--91},
  year        = {2013},
  doi         = {10.1016/j.ijindorg.2012.11.003}
}

\end{document}